\documentclass[a4paper,fleqn]{cas-dc}   
\usepackage[authoryear]{natbib}
\usepackage{booktabs}
\usepackage{tabularx}
\usepackage{makecell}
\usepackage[table]{xcolor}
\usepackage{array}
\usepackage{ragged2e}
\usepackage{placeins}
\usepackage{amsmath,amssymb,bm}
\usepackage{microtype}                  
\usepackage{float}
\def\tsc#1{\csdef{#1}{\textsc{\lowercase{#1}}\xspace}}
\tsc{WGM}
\tsc{QE}

\AtBeginDocument{\setlength{\mathindent}{0pt}}  
\definecolor{citeblue}{RGB}{0,90,180}   
\hypersetup{
  colorlinks=true,
  citecolor=citeblue,   
  linkcolor=black,      
  urlcolor=citeblue
}
\AtBeginDocument{\let\cite\citep}       
\allowdisplaybreaks[1]                          
\newenvironment{leftalign}{\begin{array}{@{}l@{}l@{}}}{\end{array}}

\begin{document}
\let\WriteBookmarks\relax
\def\floatpagepagefraction{1}
\def\textpagefraction{.001}
\let\printorcid\relax 

\shorttitle{}    
\title[mode = title]{GloSAR-CDC: A Global-Scale Benchmark for Bi-Temporal SAR Change Detection and Change Captioning}  

\author[1]{Jinqi Zhang}
\author[1]{Di Zhuang}
\author[1]{Shengren Wang}
\author[1]{Lamei Zhang}\cormark[1]
\author[1]{Bin Zou}

\address[1]{Department of Information Engineering, Harbin Institute of Technology, Harbin, China.}

\cortext[1]{Corresponding author}

\begin{abstract}
Synthetic aperture radar (SAR) enables all-weather and day-and-night Earth observation. However, existing SAR change detection (CD) datasets generally lack semantic descriptions, while current change captioning (CC) benchmarks predominantly rely on optical imagery. To address this gap, we construct GloSAR-CDC, a global-scale benchmark for joint SAR CD and CC, comprising 10,898 bitemporal Sentinel-1 image pairs, 54,490 English change captions, and corresponding pixel-level change masks. The dataset covers approximately 78 countries, 334 change scenarios, and six change categories. Furthermore, we propose SARCDC-Net, a unified framework for joint SAR CD and CC. Specifically, its Differential-Amplifier Bidirectional Attention Module (DABAM) integrates frequency-domain change enhancement, differential-amplifier circuit modulation, and bidirectional differential attention to suppress imaging-induced pseudo-changes while preserving genuine surface changes. In addition, its Bidirectional Spatial-Semantic Interaction (BSSI) module enables bidirectional information exchange between the two tasks: spatial change information guides caption generation, while language-derived semantic prototypes refine pixel-level visual representations. Extensive experiments on GloSAR-CDC demonstrate that SARCDC-Net achieves an IoU of 70.83\% for CD and a CIDEr-D score of 157.17 for CC. These results demonstrate the effectiveness of the proposed framework and the potential of GloSAR-CDC to advance joint change localization and semantic understanding in SAR imagery. The source code and dataset are publicly available at: https://github.com/hitjiao/GloSAR-CDC.

\end{abstract}


\maketitle

\section{Introduction}
Synthetic aperture radar (SAR) employs an active microwave imaging mechanism, enabling all-weather and day-and-night Earth observation. These capabilities make SAR particularly valuable for monitoring natural hazards and extreme events, such as floods, earthquakes, volcanic activities, and severe weather disasters \cite{1}. With the sustained operation of spaceborne SAR missions, particularly Sentinel-1, a growing volume of temporally and spatially comparable SAR imagery has been acquired worldwide, providing a valuable data foundation for systematic monitoring and analysis of surface changes \cite{3,zhang2026towards}.

Change detection (CD) is a fundamental task in remote sensing image understanding \cite{jiang2022survey,2}, aiming to identify changes on the Earth's surface by analyzing images acquired at different times. Conventional CD methods primarily address the question of where changes occur by generating pixel-level change maps that provide spatially precise localization. However, such maps offer limited information about what has changed and the semantic relationships among changed objects. Change captioning (CC) complements CD by generating natural language descriptions of changed objects, attributes, and spatial relationships between bitemporal observations \cite{hoxha2022changecaptioning}. By combining spatial localization with semantic interpretation, CD and CC provide complementary perspectives on surface changes \cite{liu2024changeagent,li2024lccc,cho2026codernet}. Their joint formulation therefore offers a promising direction toward comprehensive remote sensing change understanding, with potential applications in disaster assessment, urban expansion monitoring, infrastructure construction auditing, and land and ecological environment supervision. In particular, developing joint CD and CC methods for SAR imagery would extend the role of SAR from detecting the locations of surface changes to interpreting their semantic contents, thereby making SAR-based change analysis more informative.

Despite growing interest in remote sensing change interpretation, existing research has predominantly focused on optical and multispectral imagery. Datasets such as LEVIR-CC, WHU-CDC, SECOND-CC, and MOSAIC-SEN2-CC \cite{liu2022levircc,shi2024ctmtnet,karaca2025secondcc,tuzlupinar2025mosaic} provide bitemporal images, change annotations, and natural language descriptions, supporting the semantic understanding of surface changes. In parallel, datasets such as San Francisco, S1GFloods, Sen1Floods11 \cite{ealydata,saleh2024damnet,bonafilia2020sen1floods11}, and CAU-Flood \cite{he2023cross} have advanced research on SAR-based CD. However, these two research directions remain largely separated. Existing SAR datasets are primarily designed for pixel-level detection, generally provide limited semantic annotations, and cover relatively restricted types of changes. Conversely, existing CC benchmarks predominantly rely on optical or multispectral imagery and therefore do not adequately represent the distinctive imaging characteristics and complex change patterns of SAR data. As a result, existing datasets do not provide a sufficient basis for investigating the relationship between pixel-level change localization and language-level semantic interpretation in SAR imagery. The absence of a large-scale SAR benchmark that integrates diverse global scenarios, pixel-level change masks, and natural language descriptions has consequently become an important obstacle to advancing SAR-based change understanding beyond conventional pixel-level detection.

To address this data gap, we construct GloSAR-CDC, a global-scale benchmark for joint SAR CD and CC. It comprises 10,898 pairs of bitemporal Sentinel-1 images, 54,490 English change captions, and corresponding pixel-level change masks, covering approximately 78 countries, 334 distinct change scenarios, and six change categories. By establishing explicit correspondences among bitemporal SAR observations, spatial change regions, and natural language descriptions, GloSAR-CDC provides a unified data foundation for studying both the localization and semantic interpretation of surface changes in SAR imagery. Unlike existing SAR datasets that focus primarily on pixel-level annotations, GloSAR-CDC supports the joint evaluation of \textit{where} changes occur and \textit{what} those changes represent. 

Nevertheless, dataset construction is only the first step toward comprehensive SAR change understanding. Reliable change representation and effective alignment between pixel-level changes and language-level semantics remain challenging \cite{bazi2006logratio,chen2022bit}. On the one hand, multiplicative speckle noise, variations in acquisition geometry and radiometric conditions, and imaging effects such as layover, foreshortening, and radar shadow introduce intensity inconsistencies and false changes, making genuine surface variations difficult to distinguish \cite{sun2022structure}. On the other hand, SAR intensity images lack the intuitive color and texture cues of optical imagery, hindering the alignment of visual features with semantic concepts in natural language. Consequently, directly transferring optical-based CC models to SAR scenarios may fail to adequately address SAR-specific imaging disturbances and establish reliable correspondences between change localization and semantic interpretation \cite{huang2025grsgdaf}.

To address these challenges, we propose SARCDC-Net, a unified framework for joint SAR CD and CC. Its design focuses on two key questions: (1) how to extract reliable and direction-discriminative change features under complex SAR imaging conditions, while suppressing imaging-induced pseudo-changes; and (2) how to establish effective bidirectional interactions between spatial change localization and language-level semantic interpretation, so that the two tasks can mutually enhance their representations.
\begin{figure}[width=\columnwidth,pos=t]
\centering
\rmfamily\small
\includegraphics[
    width=\columnwidth,
    trim=0 0 0 0,
    clip
]{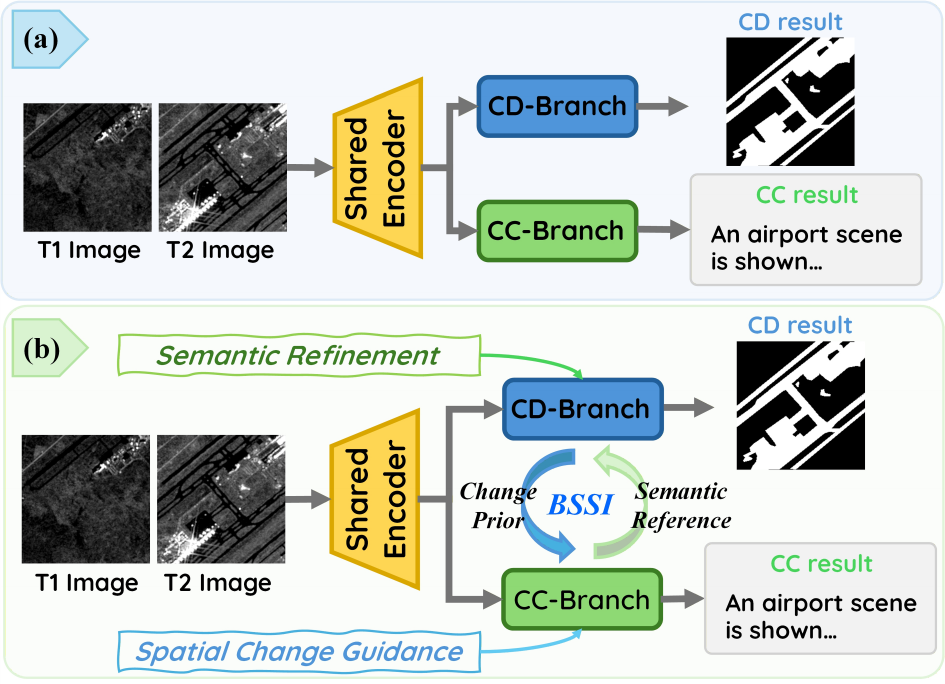}
\caption{Comparison of (a) conventional joint CD--CC models with independent branches and (b) the proposed SARCDC-Net, where BSSI exchanges information in both directions.}
\label{fig:concept}
\end{figure}

Fig. \ref{fig:concept} illustrates the overall paradigm of conventional joint CD-CC methods and our proposed SARCDC-Net. As shown in Fig. \ref{fig:concept}(a), conventional joint methods typically employ a shared encoder followed by separate CD and CC branches, with limited information exchange after feature extraction. Although such architectures enable joint optimization, they do not fully exploit the complementary information generated by the two tasks. In contrast, SARCDC-Net, illustrated in Fig. \ref{fig:concept}(b), establishes bidirectional interactions between the CD and CC branches. CD-derived spatial information guides the generation of change descriptions, while CC-derived semantic knowledge feeds back to refine pixel-level change representations. This design enables spatial localization and semantic interpretation to mutually reinforce each other, providing a more integrated approach to SAR change understanding.

To realize this bidirectional collaboration while addressing the aforementioned challenges, we introduce two complementary modules: \textit{the Differential-Amplifier Bidirectional Attention Module} (DABAM) and \textit{the Bidirectional Spatial-Semantic Interaction Module} (BSSI). DABAM is designed to improve the reliability and direction discrimination of bitemporal change representations under complex SAR imaging conditions. Inspired by differential amplifiers, it adopts a progressive three-stage architecture comprising frequency-domain change enhancement, differential amplifier circuit modulation, and bidirectional differential attention. First, it calibrates bitemporal features in the discrete cosine transform (DCT) domain according to their relative frequency variations, mitigating intensity fluctuations associated with speckle noise and radiometric disturbances. It then suppresses common-mode responses while enhancing differential components, thereby improving the discrimination between shared imaging variations and genuine temporal changes. Finally, bidirectional differential attention further suppresses symmetric pseudo-changes and highlights direction-sensitive temporal variations. Building upon the enhanced visual representations, BSSI is designed to establish explicit bidirectional information exchange between CD and CC. In the CD-to-CC direction, predicted change probabilities are used to spatially weight visual features. Global and local change tokens are then extracted through multiscale pooling and integrated with prefix prompts and spatial attention biases, guiding caption generation toward relevant change regions. In the reverse CC-to-CD direction, semantic prototypes are extracted from the hidden states of the language decoder and matched with pixel-level visual features through soft matching. These prototypes provide adaptive semantic references at the pixel level and are subsequently fused into CD features. By integrating spatial guidance from CD with semantic feedback from CC, BSSI promotes consistency between the localization of changed regions and their linguistic interpretation. 

The main contributions of this work are summarized as follows:

1) \textbf{A global-scale benchmark for SAR CD and CC, termed GloSAR-CDC, is constructed.} It comprises 10,898 pairs of bitemporal Sentinel-1 images, 54,490 English change captions, and corresponding pixel-level change masks. By integrating spatial annotations with natural language descriptions, the benchmark supports the joint study and evaluation of change localization and semantic interpretation in diverse SAR scenarios.

2) \textbf{To improve change representation under complex SAR imaging conditions, we propose a DABAM.} It adopts a progressive three-stage architecture comprising frequency-domain change enhancement, differential amplifier circuit modulation, and bidirectional differential attention to suppress imaging-induced disturbances and enhance discriminative temporal features.

3) \textbf{To address the lack of spatial-semantic interaction between CD and CC, we propose a BSSI.} It uses spatial change information to guide caption generation and language-derived semantic prototypes to refine pixel-level change representations, establishing bidirectional information exchange between spatial localization and semantic interpretation.

The remainder of this paper is structured as follows. Section~\ref{sec:related} provides an overview of related studies on remote sensing change understanding datasets, CD methods, and CC methods. Section~\ref{sec:dataset} introduces the GloSAR-CDC dataset, detailing its construction process and statistical characteristics. Section~\ref{sec:method} elaborates on the proposed SARCDC-Net, including its overall architecture, the DABAM and BSSI modules, and the associated training objective. Section~\ref{sec:exp} presents the experimental settings and results, including comparisons with state-of-the-art approaches and ablation studies. Finally, Section~\ref{sec:conclusion} summarizes the main findings, acknowledges the limitations of this study, and outlines potential directions for future research.

\section{Related Work}\label{sec:related}
\subsection{Remote Sensing Change Understanding Datasets}
Remote sensing change understanding datasets support two complementary tasks: CD, which localizes changes at the pixel level, and CC, which describes them in natural language. Despite growing interest in joint CD--CC modeling, existing datasets remain unevenly distributed across imaging modalities. SAR benchmarks mainly provide pixel-level annotations, whereas language-supervised CC datasets rely almost exclusively on optical imagery. To the best of our knowledge, no existing benchmark supports both SAR CD and CC.

SAR CD datasets have evolved from small collections of representative scenes toward larger, task-oriented benchmarks. Early datasets, including San Francisco, Ottawa, and Farmland~\cite{ealydata}, cover typical urban, flood, and agricultural changes but contain only a few bitemporal pairs. The increasing availability of Sentinel-1 imagery has facilitated the development of more extensive benchmarks, such as Sen1Floods11 \cite{bonafilia2020sen1floods11} and S1GFloods \cite{saleh2024damnet}, which primarily target flood monitoring, and CAU-Flood \cite{he2023cross}, which explores heterogeneous optical--SAR CD. Meanwhile, SEN1-2 \cite{schmitt2018sen1} and SEN12MS \cite{schmitt2019sen12ms} provide multimodal resources for SAR--optical representation learning. Although image--text datasets such as FSAR~\cite{zhang2026fsar}, SARLANG~\cite{SARLANG}, and SAR-TEXT~\cite{SAR-TEXT} introduce language supervision for SAR imagery, their focus is static scene understanding rather than temporal change interpretation.

In contrast, CC datasets are predominantly developed from optical bitemporal imagery. LEVIR-CC \cite{liu2022levircc} establishes a large-scale benchmark with manually annotated captions, while DubaiCC \cite{dubaicc} and WHU-CDC \cite{shi2024ctmtnet} broaden the coverage of urban changes and changed object categories. Beyond caption annotations, SECOND-CC \cite{karaca2025secondcc} incorporates semantic segmentation supervision, and more recent datasets explore multispectral observations, disaster-related descriptions, and object-level spatial grounding, as represented by MOSAIC-SEN2-CC \cite{tuzlupinar2025mosaic}, RSCC \cite{chen2026rscc}, and DescribeEarth \cite{li2026describeearth}, respectively. Efforts to integrate pixel-level localization with language descriptions have also emerged. LEVIR-MCI \cite{liu2024changeagent} extends LEVIR-CC with pixel-level change masks, while WHU-CDC provides both CD and CC annotations for joint learning. Nevertheless, these benchmarks are based on RGB or multispectral optical imagery and cannot directly address the characteristics of SAR observations. Thus, a benchmark integrating bitemporal SAR imagery, pixel-level change masks, and natural language descriptions remains necessary, motivating the construction of GloSAR-CDC.

\subsection{Remote Sensing Change Detection Models}
Optical and SAR CD share the objective of identifying temporal changes but differ in their dominant sources of uncertainty. Optical methods mainly exploit spectral and spatial variations, whereas SAR methods must additionally handle speckle noise, radiometric fluctuations, and imaging-geometry differences~\cite{chen2026dachanger}.

Early optical CD methods relied on statistical comparisons of bitemporal observations, including Change Vector Analysis~\cite{malila1980cva} and Multivariate Alteration Detection~\cite{nielsen1998mad}. With the development of deep learning, CNN-based methods shifted the focus toward discriminative feature fusion and multi-scale representation. FC-Siam~\cite{daudt2018fcsiam} established feature concatenation and subtraction as basic bitemporal fusion strategies, while SNUNet-CD~\cite{fang2022snunetcd} and DSIFN~\cite{zhang2020dsifn} enhanced multi-scale feature learning through dense connections and deep supervision. Subsequent attention-based architectures, such as STANet~\cite{chen2020stanet}, BIT~\cite{chen2022bit}, and ChangeFormer~\cite{bandara2022changeformer}, further modeled spatial dependencies and cross-temporal relationships through attention mechanisms, semantic tokens, and hierarchical encoding. More recently, CDMamba~\cite{zhang2025cdmamba} explored state space models for efficient global context modeling. These developments have progressively improved the representation and interaction of bitemporal optical features.

For SAR CD, however, effective temporal modeling also requires robustness to speckle and complex scattering effects. Early approaches commonly constructed log-ratio difference images and generated clustering-based pseudo-labels for unsupervised detection~\cite{bazi2006logratio}. Deep learning methods subsequently explored complementary spatial, frequency, and structural representations. For example, DDNet~\cite{qu2022ddnet} combines spatial features with frequency-domain DCT coefficients, whereas CAMixer~\cite{zhang2023camixer} integrates convolution and attention to preserve change boundaries. To address the loss of structural details and the influence of heterogeneous imaging conditions, DAFNet~\cite{zhong2025dafnet} combines multi-directional gradients with ViT features, while structure-based approaches exploit patch relationships and adaptive graphs to improve robustness to speckle and acquisition variations~\cite{sun2022structure,huang2025grsgdaf}. From a complementary perspective, S3CD~\cite{li2025s3cd} builds on low-rank representation~\cite{liu2013lrr} and imposes joint low-rank and sparse constraints to capture global and local dependencies in multiview SAR features without supervision.

Despite these advances, reliable SAR CD remains challenging because imaging disturbances can produce pseudo-changes that obscure genuine temporal variations. Furthermore, most existing methods focus on pixel-level localization without incorporating semantic descriptions.

\subsection{Remote Sensing Change Captioning Models}
CC aims to describe semantic changes between bitemporal images in natural language. Existing methods have progressively improved temporal feature representation and visual--semantic alignment, but remain predominantly designed for optical imagery. The integration of CD and CC, particularly for SAR observations, is still underexplored~\cite{wang2026hisem}.

Early CC approaches typically combined CNN-based visual encoders with LSTM language decoders~\cite{chouaf2021captioning}. Transformer-based methods subsequently placed greater emphasis on cross-temporal interaction and discriminative change representation. RSICCformer \cite{liu2022levircc} employs a dual-branch Transformer with difference enhancement, while Chg2Cap and PSNet \cite{chang2023chg2cap,liu2023psnet} improve local change refinement and multi-scale perception. Further advances in bitemporal feature interaction and representation learning are explored by MFRNet \cite{xu2024mfrnet} and Intertemporal \cite{li2024intertemporal}. Other studies investigate complementary modeling strategies, including state space modeling in RSCaMa \cite{liu2024rscama} and frequency-domain feature extraction in FST-Net \cite{zou2025fstnet}. Beyond conventional captioning architectures, vision-language models have enabled more flexible semantic reasoning. PromptCC~\cite{liu2023promptcc} uses task-specific prompts and pretrained vision-language knowledge to improve change perception and description generation, whereas ChangeChat~\cite{deng2025changechat} supports interactive bitemporal analysis through captioning, change localization, and category-wise quantification.

Alongside these developments, joint CD--CC methods have sought to connect pixel-level localization with semantic description. Existing approaches explore different forms of cross-task collaboration: CTMTNet \cite{shi2024ctmtnet} shares visual representations across task-specific decoders, whereas Pix4Cap \cite{liu2024pix4cap} uses pixel-level CD pseudo-labels to enhance caption generation. KCFI \cite{yang2025kcif} incorporates key changed regions as visual evidence for LLM-based descriptions, while Semantic-CC \cite{zhu2024semanticcc} introduces pixel-level semantic guidance for visual--textual alignment. More comprehensive interaction frameworks have also emerged. Change-Agent~\cite{liu2024changeagent} unifies pixel-level detection, semantic-level captioning, and LLM-based interactive analysis, while LCCC~\cite{li2024lccc} exploits semantic feedback and cross-task interaction to improve both tasks. Collectively, these methods demonstrate a shift from independent task learning toward collaborative change understanding, although their visual representations and interaction mechanisms are primarily developed for optical imagery.

In summary, existing CC methods have advanced bitemporal representation learning and vision--language alignment. However, how to adapt these capabilities to SAR-specific imaging conditions and establish effective bidirectional interaction between CD and CC remains an open problem. 

\section{The GloSAR-CDC Dataset}\label{sec:dataset}
\subsection{Data Collection and Annotation}
\begin{figure*}[t]
\centering
\includegraphics[width=0.9\linewidth]{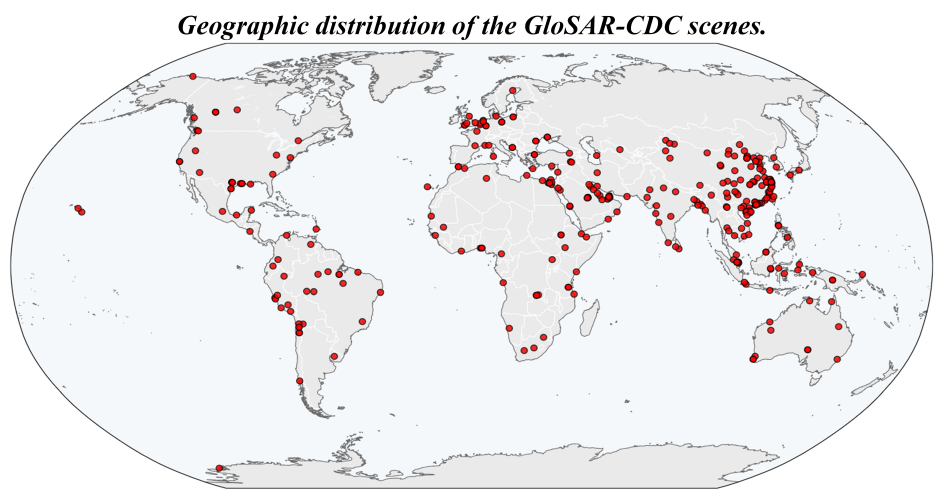}
\caption{Global geographical distribution of the 334 GloSAR-CDC scenarios across seven continents.}
\label{fig:world_map}
\end{figure*}

To construct a global bitemporal SAR change understanding benchmark covering diverse real-world surface dynamics, we adopt a historical event-driven data collection strategy. First, we leverage GPT-4o to assist in curating a candidate library of major historical surface change events, each annotated with its occurrence time and geographic coordinates, spanning urban development, transportation infrastructure, coastal engineering, industrial development, natural disasters, and ecological evolution. As illustrated in Fig.~\ref{fig:world_map}, this process yields 334 distinct scenarios distributed across all seven continents. Based on the geographic coordinates and temporal windows of these events, we retrieve bitemporal Sentinel-1 SAR imagery via Google Earth Engine. To ensure radiometric and geometric consistency across bitemporal pairs, we prioritize acquisitions with identical viewing geometries, uniformly utilizing Interferometric Wide swath mode data with dual polarization exported at a spatial resolution of 10\,m.

\begin{figure*}[t]
\centering
\includegraphics[width=\linewidth]{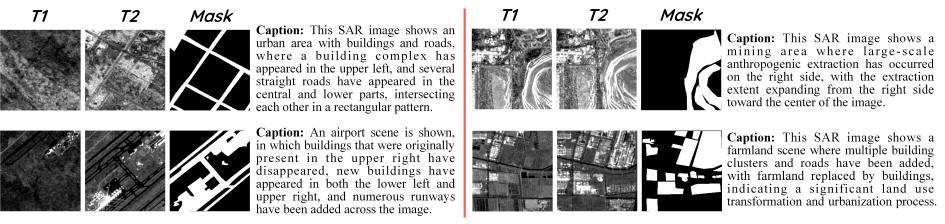}
\caption{Representative examples of GloSAR-CDC, including bitemporal SAR images (T1 and T2), change masks, and corresponding captions.}
\label{fig:example}
\end{figure*}

To expand the sample volume and enrich the diversity of change patterns in the benchmark, we first perform patch-based cropping on the retrieved bitemporal SAR image pairs for data augmentation. During the annotation phase, both pixel-level change masks and initial change captionings are produced strictly through manual annotation by five annotators trained under a unified protocol. For each bitemporal SAR image pair, annotators first perform pixel-by-pixel visual interpretation to delineate the binary change mask. Subsequently, considering the spatial layout, target attributes, and physical evolution observed between the two timestamps, they compose an initial natural language description of the primary surface changes. To enhance linguistic diversity without altering the underlying semantics, we use GPT-4o to perform semantic-preserving paraphrasing on each human-verified caption. Every pair therefore carries five references: one human-written caption and four GPT-4o paraphrases. 

Overall, the construction of GloSAR-CDC follows a complete five-stage pipeline: \textit{historical event discovery} $\rightarrow$ \textit{spatiotemporally constrained SAR retrieval} $\rightarrow$ \textit{manual pixel-level mask annotation} $\rightarrow$ \textit{manual semantic description} $\rightarrow$ \textit{linguistic augmentation}. This workflow ensures the physical interpretability of change events, geometric consistency between SAR observations, reliability of pixel-level masks, and richness of textual supervision. Representative dataset samples, comprising bitemporal SAR images ($T_1$ and $T_2$), pixel-level change masks, and corresponding detailed captions, are presented in Fig.~\ref{fig:example}.

GloSAR-CDC adopts a strict scene-level partitioning strategy to prevent data leakage, ensuring that all image patches derived from the same physical event are exclusively assigned to one of the training, validation, or test sets. As reported in Table \ref{tab:splits}, the resulting dataset contains 10,898 complete T1/T2/Mask triplets, which are divided into training, validation, and test sets at a ratio of 65\%, 15\%, and 20\%, respectively, comprising 7,098, 1,635, and 2,165 image pairs. Specifically, the three subsets contain 4,124/ 946/ 1,228 changed pairs, respectively, yielding 6,298 changed pairs in total, while the remaining 4,600 pairs are unchanged, including 2,974/ 689/ 937 pairs in the respective subsets.

\begin{table}[!htbp]
\centering
\small
\caption{Composition of the GloSAR-CDC dataset across training, validation, and test sets.}
\label{tab:splits}
\begin{tabular}{lrrr}
\toprule
\textbf{Split} & \textbf{Changed} & \textbf{Unchanged} & \textbf{Total} \\
\midrule
Train & 4{,}124 & 2{,}974 & 7{,}098 \\
Val   & 946 & 689 & 1{,}635 \\
Test  & 1{,}228 & 937 & 2{,}165 \\
\midrule
\textbf{Total} & \textbf{6{,}298} & \textbf{4{,}600} & \textbf{10{,}898} \\
\bottomrule
\end{tabular}
\end{table}

\subsection{Dataset Statistics and Analysis}
\begin{figure*}[t]
\centering
\includegraphics[width=\linewidth]{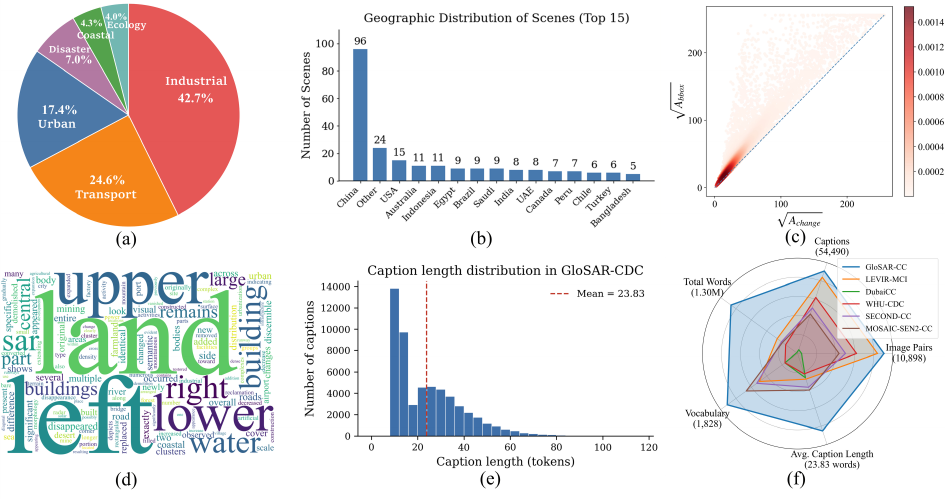}
\caption{Statistics of GloSAR-CDC and comparison with existing CC datasets. (a) Distribution of the six change categories. (b) Number of scenarios in the 15 most frequent countries and regions. (c) Relation between the change area and its bounding-box area (square-root scale; color denotes density). (d) Caption word cloud. (e) Caption-length distribution; the red dashed line marks the mean (23.83 words). (f) Comparison in image pairs, captions, total words, average caption length, and vocabulary size.}
\label{fig:tongji}
\end{figure*}

To provide a comprehensive characterization of GloSAR-CDC, we analyze its change category composition, geographical distribution, spatial characteristics, and linguistic properties, as summarized in Fig. \ref{fig:tongji}. We further compare it with existing bitemporal remote sensing CD and CC datasets in terms of data modality, annotation types, change category coverage, and dataset scale, as presented in Table \ref{tab:dataset_comparison}.

\noindent\textbf{Category Composition.} As illustrated in Fig. \ref{fig:tongji}(a), surface changes in GloSAR-CDC are grouped into six major categories according to their characteristics and underlying processes. Industrial changes constitute the largest proportion (42.7\%), followed by transportation-related changes (24.6\%) and urban changes (17.4\%). Disaster-related events account for 7.0\% of the dataset, while coastal changes and ecological changes represent 4.3\% and 4.0\%, respectively. This distribution shows that GloSAR-CDC spans a broad spectrum of surface dynamics, with a substantial emphasis on anthropogenic activities, particularly industrial development, transportation infrastructure expansion, and urbanization. Meanwhile, the inclusion of disaster-related, coastal, and ecological changes further enables the dataset to capture surface transformations associated with natural disturbances and environmental evolution. Overall, this diverse category composition provides a comprehensive representation of both human-induced and natural surface changes.

\noindent\textbf{Geographical Distribution.} Regarding geographical distribution, GloSAR-CDC exhibits broad global coverage, with scenes spanning Asia, Europe, Africa, North and South America, Oceania, and Antarctica. As illustrated in Fig. \ref{fig:world_map}, the dataset comprises 334 scenarios spanning approximately 78 countries and regions. Each red marker represents the centroid of a country containing at least one scenario, with marker size proportional to the number of scenarios in that country. Fig. \ref{fig:tongji}(b) further presents the distribution of scenarios across the top 15 countries and regions. China contributes the largest number of scenes (96), followed by the United States (15), Australia and Indonesia (11 each), which reflects the breadth of the geographical coverage. The diversity of geographical and climatic settings provides a valuable basis for investigating SAR-observed surface changes under different regional conditions.

\noindent\textbf{Spatial Characteristics.} The spatial characteristics of the change masks are further analyzed in Fig. \ref{fig:tongji}(c). The scatter plot illustrates the relationship between the square roots of the actual change area and its axis-aligned bounding-box area for randomly sampled instances. Most samples cluster in the lower range, which means that relatively small changed regions dominate the dataset. As the actual change area increases, the data points increasingly deviate from the diagonal reference line, suggesting a growing difference between the bounding-box extent and the actual changed area. This pattern reflects considerable variations in the spatial extent, shape, and compactness of changed regions, highlighting the scale and morphological diversity of change targets.

\noindent\textbf{Linguistic Characteristics.} Regarding linguistic annotations, GloSAR-CDC provides 54,490 natural language captions totaling 1.3M words and a vocabulary of 1,828 unique words. Caption lengths range from 8 to 113 words with an average of 23.83 words. As depicted in Fig.~\ref{fig:tongji}(e), the length distribution is markedly right-skewed, peaking around 10--15 words with a long tail extending beyond 100 words; shorter captions typically describe localized, single-type changes, whereas longer ones articulate multiple co-occurring changes and complex spatial layouts. Furthermore, the word cloud in Fig.~\ref{fig:tongji}(d) highlights the prominence of both object-level nouns (e.g., \textit{land}, \textit{building}, \textit{water}, \textit{road}) and explicit spatial descriptors (e.g., \textit{upper}, \textit{lower}, \textit{left}, \textit{right}, \textit{central}). The annotations therefore cover not only the changed objects themselves, but also their spatial positions and relational layouts in the scene.

\begin{table*}[t]
\centering
\caption{Comparison of GloSAR-CDC with existing bitemporal remote sensing CD and CC datasets in modality, annotation type, change categories, and scale. ``Cap.'' and ``Mask'' indicate caption and change-mask annotations; MS denotes multispectral; ``Avg. Len.'' is the average caption length in words.}
\label{tab:dataset_comparison}
\renewcommand{\arraystretch}{1.25}
\setlength{\tabcolsep}{4pt} 
\begin{tabularx}{\textwidth}{
    >{\centering\arraybackslash}p{2.3cm}
    >{\centering\arraybackslash}p{1cm}
    >{\centering\arraybackslash}p{0.85cm}
    >{\centering\arraybackslash}p{0.85cm}
    >{\RaggedRight\arraybackslash}X
    >{\centering\arraybackslash}p{1.0cm}
    >{\centering\arraybackslash}p{1.0cm}
    >{\centering\arraybackslash}p{0.9cm}
    >{\centering\arraybackslash}p{0.9cm}
}
\toprule
\textbf{Dataset} & \textbf{Modality} & \textbf{Cap.} & \textbf{Mask}
& \textbf{Change Types} & \textbf{Pairs} & \textbf{Captions}
& \textbf{Avg. Len.} & \textbf{Vocab.} \\
\midrule
San Francisco       & SAR & No  & Yes & Urban & 1      & --    & --    & -- \\
Ottawa              & SAR & No  & Yes & Flooding            & 1      & --    & --    & -- \\
Farmland         & SAR & No  & Yes & Farmland    & 1      & --    & --    & -- \\
S1GFloods           & SAR & No  & Yes & Flooding            & 5,360  & --    & --    & -- \\
Sen1Floods11        & SAR & No  & Yes & Flooding            & 446    & --    & --    & -- \\
CAU-Flood           & RGB/SAR & No  & Yes & Flooding            & 18,302 & --    & --    & -- \\
LEVIR-MCI           & RGB & Yes & Yes & Building, road & 10,077 & 50,385 & 7.89 & 995 \\
DubaiCC             & RGB & Yes & No  & Road, building, vegetation, water, island & 500 & 2,500 & 7.46 & 329 \\
WHU-CDC             & RGB & Yes & Yes & Building, parking lot, road, vegetation, water & 7,434 & 37,170 & 6.26 & 327 \\
SECOND-CC           & RGB & Yes & No  & Vegetation, bare ground, tree, water, building, playground & 6,041 & 30,205 & 10.40 & 1,060 \\
MOSAIC-SEN2-CC      & MS & Yes & No & Wildfire, flood, wetland, glacier, urban, agriculture & 5,232 & 26,160 & 11.27 & 1,334 \\
\rowcolor{blue!8}
\textbf{GloSAR-CDC} & \textbf{SAR} & \textbf{Yes} & \textbf{Yes} & \textbf{Urban, disaster, coastal, ecology, industrial, transportation} & \textbf{10,898} & \textbf{54,490} & \textbf{23.83} & \textbf{1,828} \\
\bottomrule
\end{tabularx}
\end{table*}

\noindent\textbf{Comparison with Existing Datasets.} By combining Table \ref{tab:dataset_comparison} and Fig. \ref{fig:tongji}(f), we compare GloSAR-CDC with existing bitemporal remote sensing CD and captioning datasets in terms of data modality, annotation types, change category coverage, and dataset scale. Regarding modality and annotation types, most existing SAR datasets, including San Francisco, Ottawa, Farmland, S1GFloods, Sen1Floods11, and CAU-Flood \cite{ealydata, saleh2024damnet, bonafilia2020sen1floods11, he2023cross}, provide pixel-level mask annotations but lack natural language captions, with many focusing on specific change scenarios. Among optical datasets, LEVIR-MCI \cite{liu2024changeagent} and WHU-CDC \cite{shi2024ctmtnet} provide both caption and mask annotations, whereas DubaiCC \cite{dubaicc}, SECOND-CC \cite{karaca2025secondcc}, and MOSAIC-SEN2-CC \cite{tuzlupinar2025mosaic} provide captions without pixel-level change masks. In contrast, GloSAR-CDC integrates both annotation types for bitemporal SAR imagery, addressing the lack of SAR-based datasets that jointly support CD and CC.

Regarding change category coverage, existing datasets generally focus on a limited range of change types. SAR datasets predominantly address specific scenarios, such as flooding, farmland changes, or urban changes, while optical datasets typically cover categories such as buildings, roads, vegetation, and water bodies. GloSAR-CDC extends this coverage to a broader range of surface dynamics, including urban development, transportation infrastructure, coastal changes (port expansion and land reclamation), industrial development (mineral resource and energy infrastructure), natural disasters, and ecological and environmental changes. As further illustrated in Fig. \ref{fig:tongji}(f), GloSAR-CDC also offers substantial data scale and linguistic diversity, comprising 10,898 image pairs and 54,490 captions. Its average caption length (23.83), vocabulary size (1,828), and total word count (1.3M) exceed those of the representative optical CC datasets included in the comparison, namely LEVIR-MCI, DubaiCC, WHU-CDC, SECOND-CC, and MOSAIC-SEN2-CC. One difference should be kept in mind when reading these linguistic statistics: the references of the optical datasets above are entirely human-written, whereas four of the five GloSAR-CDC references are paraphrases of a human caption. The larger average length and vocabulary of GloSAR-CDC therefore partly reflect the generative augmentation rather than a richer annotation effort alone. Overall, GloSAR-CDC combines large-scale bitemporal SAR data, diverse change categories, and detailed linguistic annotations, providing a unified benchmark for pixel-level change detection and semantically rich CC.

\subsection{Unique Value of GloSAR-CDC}
To the best of our knowledge, GloSAR-CDC is the first large-scale SAR dataset that jointly provides pixel-level change masks and natural-language change descriptions, and it covers a wider range of regions and change categories than existing SAR change understanding datasets. It has three main features.

First, it unifies SAR CD and CC. By providing bitemporal SAR images, pixel-level change masks, and dense captions, GloSAR-CDC enables models to learn both where changes occur and what has changed within a unified framework, extending conventional SAR CD to CC and vision-language understanding.

Second, it establishes a globally distributed benchmark covering diverse change categories. Its scenarios span seven continents and encompass urban development, transportation infrastructure, coastal changes, industrial development, natural disasters, and ecological and environmental changes, enabling more comprehensive evaluation across geographical settings and change types.

Third, it provides large-scale linguistic supervision with spatial semantics. The dataset contains 54,490 captions, with an average length of 23.83 words and a vocabulary of 1,828 unique words. Thus, GloSAR-CDC provides a unified data foundation not only for SAR CD but also for change localization, captioning, and joint SAR vision-language learning.

\section{Method}\label{sec:method}
\subsection{Overall Architecture}
\begin{figure*}[t]
\centering
\includegraphics[width=\linewidth]{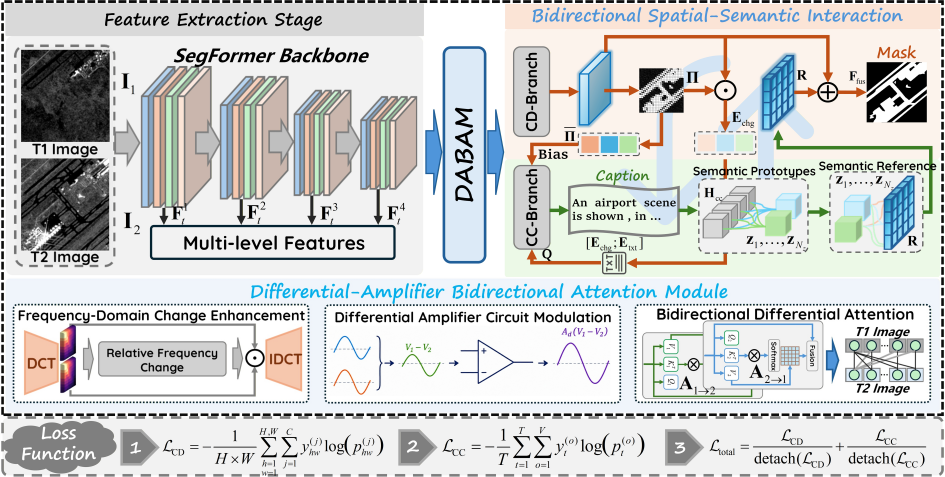}
\caption{Overall architecture of SARCDC-Net. A shared encoder and DABAM extract direction-discriminative bitemporal change features for the CD and CC branches, while BSSI exchanges spatial change priors (CD→CC) and semantic references (CC→CD) between them.}
\label{fig:overall}
\end{figure*}

The overall architecture of SARCDC-Net is illustrated in Fig. \ref{fig:overall}. Given a bitemporal SAR pair $\mathbf{I}_{1},\mathbf{I}_{2}\in\mathbb{R}^{C_{\mathrm{in}}\times H\times W}$ acquired over the same region, SARCDC-Net jointly predicts a binary change mask $\hat{\mathbf{M}}\in\{0,1\}^{H\times W}$ and a natural-language description $\mathcal{Y}=(w_{1},\dots,w_{T})$ of the observed changes. A shared hierarchical encoder first extracts multi-scale features from both images. The deepest-stage tokens are then refined by two branch-specific DABAM instances, each of which models direction-sensitive temporal interactions, before entering a CD branch that estimates the pixel-level change mask and a CC branch that generates the change caption. Finally, BSSI couples the two branches bidirectionally: spatial change evidence from the CD branch guides caption generation, while caption semantics from the CC branch in turn refine the visual change representation.

We adopt SegFormer-MiT-B1\cite{xie2021segformer} as the shared encoder, applying identical weights to both acquisitions so that the two inputs lie in a common feature space:
\begin{equation}
\mathbf{F}_{t}^{l}=\mathcal{E}_{l}\!\left(\mathbf{I}_{t}\right),\quad t\in\{1,2\},\ l\in\{1,\dots,4\},
\label{eq:encoder}
\end{equation}
where $\mathcal{E}_{l}(\cdot)$ is the $l$-th stage, $\mathbf{F}_{t}^{l}\in\mathbb{R}^{B\times d_{l}\times H_{l}\times W_{l}}$, $B$ is the batch size, $d_{l}\in\{64,128,320,512\}$, and $H_{l}=H/2^{l+1}$, $W_{l}=W/2^{l+1}$.

\textbf{CD branch.} The CD branch is a multi-scale difference-fusion decoder built from convolutional layers. At each level $l$, it combines a learned convolutional difference with the channel-wise cosine similarity, which is less sensitive to radiometric scale, and fuses the result with the two temporal features. The fused representations are then aggregated top-down in a feature-pyramid manner:
\begin{equation}
\begin{leftalign}
\boldsymbol{\Delta}^{l}&{}=\mathrm{BN}\!\big(\mathrm{Conv}_{1\times1}(\mathbf{F}_{2}^{l}-\mathbf{F}_{1}^{l})\big)+\cos\!\big(\mathbf{F}_{1}^{l},\mathbf{F}_{2}^{l}\big),\\
\mathbf{U}^{l}&{}=\mathrm{Conv}_{3\times3}\!\big([\mathbf{F}_{1}^{l};\boldsymbol{\Delta}^{l};\mathbf{F}_{2}^{l}]\big),
\end{leftalign}
\label{eq:diff}
\end{equation}
\begin{equation}
\begin{leftalign}
\mathbf{P}^{4}&{}=\mathrm{Up}_{4}\!\big(\mathbf{U}^{4}\big),\\
\mathbf{P}^{l}&{}=\mathrm{Up}_{l}\!\big(\mathbf{U}^{l}+\mathbf{P}^{l+1}\big),\ l=3,2,1,
\end{leftalign}
\label{eq:topdown}
\end{equation}
where $[\cdot;\cdot]$ is channel-wise concatenation, $\cos(\cdot,\cdot)$ yields a single-channel map that is broadcast over channels, and $\mathrm{Up}_{l}$ is a $1\times1$ convolution followed by a $2\times$ transposed convolution. The aggregated feature $\mathbf{F}=\mathbf{P}^{1}\in\mathbb{R}^{B\times C_{\mathrm{cd}}\times h\times w}$ ($C_{\mathrm{cd}}=128$, $h=H/2$) is upsampled by $2\times$ and mapped by a $1\times1$ convolution to the full-resolution logits $\mathbf{M}=\mathcal{H}_{\mathrm{seg}}(\mathbf{F})\in\mathbb{R}^{B\times 2\times H\times W}$.

\textbf{CC branch.} The CC branch is a Transformer-based captioner. It takes the deepest-stage bitemporal features, compresses their concatenation into a visual memory $\mathbf{H}_{\mathrm{vis}}\in\mathbb{R}^{B\times L\times D}$, and generates the caption $\mathcal{Y}$ autoregressively with a single-layer Transformer decoder that cross-attends to $\mathbf{H}_{\mathrm{vis}}$. Its last-layer hidden states over the caption tokens are denoted $\mathbf{H}_{\mathrm{cc}}$.

\subsection{Differential-Amplifier Bidirectional Attention Module}
\begin{figure}[width=\columnwidth,pos=t]
\centering
\rmfamily\small
\includegraphics[
    width=0.8\columnwidth,
    trim=0 0 0 0,
    clip
]{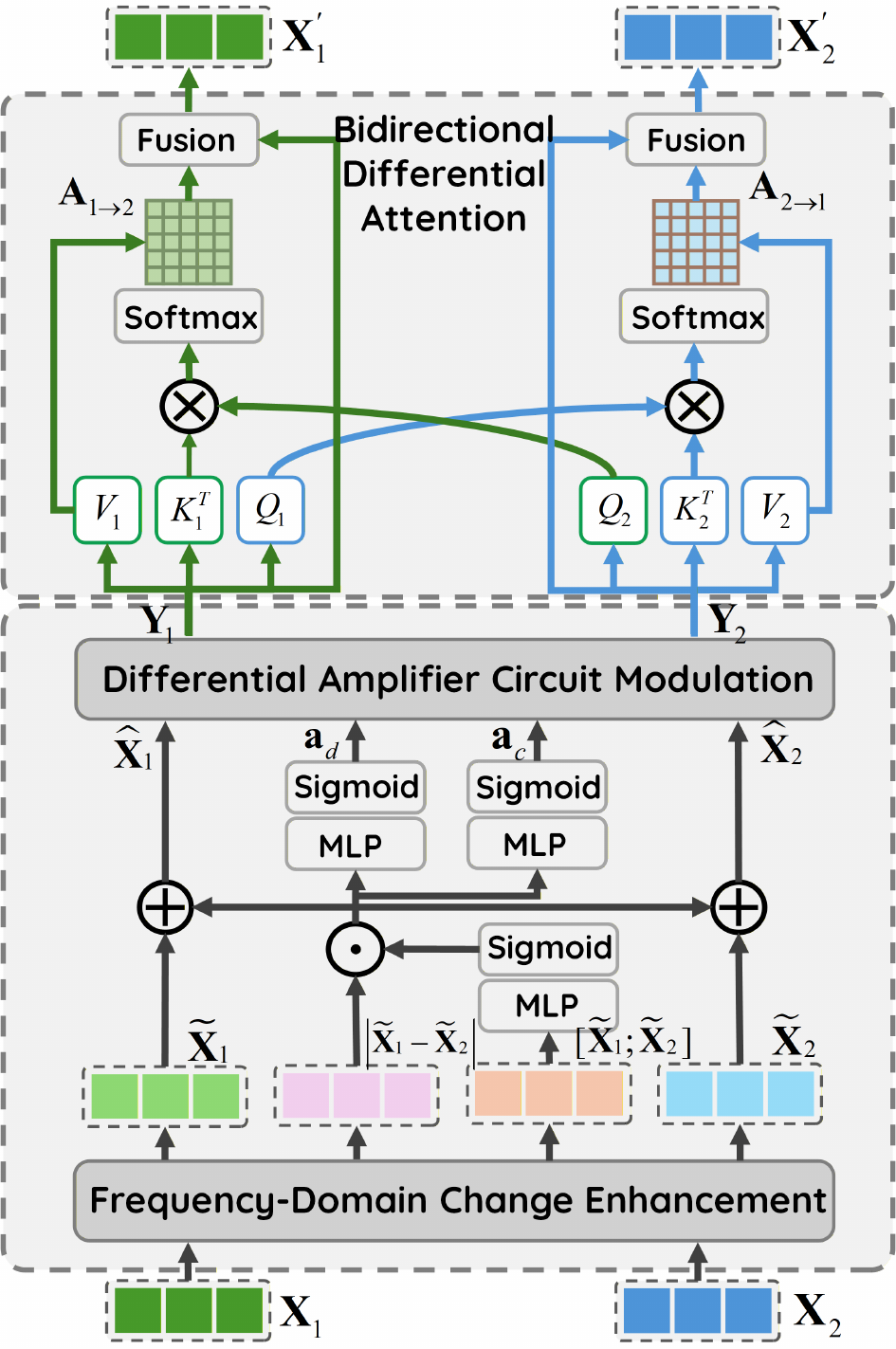}
\caption{Structure of DABAM, it adopts a progressive three-stage architecture comprising frequency-domain change enhancement, differential amplifier circuit modulation, and bidirectional differential attention.}
\label{fig:DABAM}
\end{figure}

Multiplicative speckle, imaging geometry, and radiometric perturbations cause spurious changes in SAR pairs. Following the principle of a differential amplifier, which amplifies the differential mode while suppressing the common mode, DABAM comprises three stages (Fig.~\ref{fig:DABAM}): frequency-domain change enhancement, differential amplifier circuit modulation, and bidirectional differential attention.

DABAM operates on the deepest-stage encoder features $\mathbf{F}_{t}^{4}\in\mathbb{R}^{B\times d_{4}\times h_{0}\times w_{0}}$ from Eq.~\eqref{eq:encoder}, where $h_{0}=H_{4}$ and $w_{0}=W_{4}$. After adding a learnable two-dimensional positional embedding, $\mathbf{F}_{t}^{4}$ is flattened into the token sequence $\mathbf{X}_{t}\in\mathbb{R}^{B\times L\times D}$ with $L=h_{0}w_{0}$ and $D=d_{4}$. The CD and CC branches each own a separate DABAM instance with the same structure but independent weights, and both take $\mathbf{X}_{1},\mathbf{X}_{2}$ as input. Each DABAM layer passes $\mathbf{X}_{t}$ through the three stages below to produce the enhanced tokens $\mathbf{X}_{t}^{\prime}$, and $N_{\mathrm{L}}=3$ such layers are stacked. The CD instance replaces $\mathbf{F}_{t}^{4}$ in Eq.~\eqref{eq:diff} with the output of the last layer, and the CC instance provides the bitemporal features from which $\mathbf{H}_{\mathrm{vis}}$ is built.

\subsubsection{Frequency-Domain Change Enhancement}
\label{sec:freq}
The token sequences $\mathbf{X}_{t}$ are first restored to their spatial layout $h_{0}\times w_{0}$ and transformed by an orthonormal DCT-II:
\begin{equation}
\mathbf{S}_{t}=\boldsymbol{\Psi}_{h}\mathbf{X}_{t}\boldsymbol{\Psi}_{w}^{\top},\quad t\in\{1,2\},
\label{eq:dct}
\end{equation}
where $\psi_{u,x}=c_{u}\cos\!\left[\pi u\left(x+\tfrac{1}{2}\right)/\nu\right]$, $c_{0}=\sqrt{1/\nu}$, $c_{u}=\sqrt{2/\nu}$ for $u>0$, and $\nu$ is the length of the transformed dimension. To reduce sensitivity to intensity-scale variations, we compute a normalized relative frequency change:
\begin{equation}
\mathbf{S}_{\mathrm{rel}}=\frac{\left|\mathbf{S}_{1}-\mathbf{S}_{2}\right|}{\left|\mathbf{S}_{1}\right|+\left|\mathbf{S}_{2}\right|+\epsilon},
\label{eq:drel}
\end{equation}
where $\epsilon$ is a small constant for numerical stability. This normalization reduces sensitivity to common multiplicative scaling in the frequency responses of the two acquisitions. A lightweight frequency attention module then produces time-specific frequency weights:
\begin{equation}
\boldsymbol{\Omega}_{t}=\sigma\!\Big(\mathbf{W}_{\mathrm{f}}\,\delta\big(\mathrm{BN}(\mathbf{W}_{\mathrm{dw}}*\left[\mathbf{S}_{t};\mathbf{S}_{\mathrm{rel}}\right])\big)\Big),
\quad t\in\{1,2\},
\label{eq:omega}
\end{equation}
where $\mathbf{W}_{\mathrm{dw}}$ is a depth-wise $3\times3$ convolution, $\mathrm{BN}$ denotes batch normalization, $\delta$ is GELU, and $\mathbf{W}_{\mathrm{f}}$ is a $1\times1$ convolution. The weighted frequency responses are mapped back to the spatial domain by the IDCT, yielding time-specific change enhancement terms:
\begin{equation}
\mathbf{A}_{t}=
\boldsymbol{\Psi}_{h}^{\top}
\big(\boldsymbol{\Omega}_{t}\odot\mathbf{S}_{\mathrm{rel}}\big)
\boldsymbol{\Psi}_{w},
\quad t\in\{1,2\}.
\end{equation}
The enhanced features are then formulated as
\begin{equation}
\tilde{\mathbf{X}}_{t}=\mathbf{X}_{t}+\mathbf{A}_{t},
\quad t\in\{1,2\}.
\label{eq:freqout}
\end{equation}
Since the frequency attention weights are conditioned on the respective temporal frequency features, the two enhancement terms can capture distinct responses to the relative frequency changes. This enables frequency-domain change cues to contribute directly to the subsequent differential feature extraction. The enhanced features $\tilde{\mathbf{X}}_{1}$ and $\tilde{\mathbf{X}}_{2}$ are then fed to the differential amplifier.

\subsubsection{Differential Amplifier Circuit Modulation}
Rather than using the raw feature difference as change evidence, we first estimate a channel-wise reliability gate from the paired features and use it to filter the difference:
\begin{equation}
\begin{leftalign}
\mathbf{F}_{\mathrm{dif}}&{}=\left|\tilde{\mathbf{X}}_{1}-\tilde{\mathbf{X}}_{2}\right|,\\
\mathbf{G}_{\mathrm{r}}&{}=\sigma\!\Big(\mathbf{W}_{2}^{g}\,\mathrm{ReLU}\big(\mathbf{W}_{1}^{g}[\tilde{\mathbf{X}}_{1};\tilde{\mathbf{X}}_{2}]\big)\Big),\\
\mathbf{F}_{\mathrm{ref}}&{}=\mathbf{G}_{\mathrm{r}}\odot\mathbf{F}_{\mathrm{dif}},
\end{leftalign}
\label{eq:achg}
\end{equation}
where $\mathbf{W}_{1}^{g}\in\mathbb{R}^{(D/\eta)\times 2D}$, $\mathbf{W}_{2}^{g}\in\mathbb{R}^{D\times(D/\eta)}$ ($\eta=4$), and $\mathbf{G}_{\mathrm{r}}\in[0,1]^{B\times L\times D}$ separates genuine changes from noise. The refined difference is then added back to both acquisitions to obtain the enhanced features
\begin{equation}
\hat{\mathbf{X}}_{t}=\tilde{\mathbf{X}}_{t}+\mathbf{F}_{\mathrm{ref}},\quad t\in\{1,2\}.
\label{eq:enh}
\end{equation}
Conditioned on the refined difference $\mathbf{F}_{\mathrm{ref}}$, the differential-mode gain and common-mode suppression coefficient are
\begin{equation}
\begin{leftalign}
\mathbf{a}_{d}&{}=1+\sigma\!\big(\mathrm{MLP}_{d}(\mathbf{F}_{\mathrm{ref}})\big)\in(1,2),\\
\mathbf{a}_{c}&{}=\sigma\!\big(\mathrm{MLP}_{c}(\mathbf{F}_{\mathrm{ref}})\big)\in(0,1).
\end{leftalign}
\label{eq:gain}
\end{equation}
The bitemporal features are decomposed into common- and differential-mode components, modulated separately, and recombined into two phases:
\begin{equation}
\begin{leftalign}
\mathbf{F}_{\mathrm{com}}&{}=\tfrac{1}{2}(\hat{\mathbf{X}}_{1}+\hat{\mathbf{X}}_{2}),\\
\mathbf{F}_{\mathrm{dfm}}&{}=\hat{\mathbf{X}}_{1}-\hat{\mathbf{X}}_{2},\\
\mathbf{Y}_{1}&{}=\mathbf{a}_{c}\odot\mathbf{F}_{\mathrm{com}}+\tfrac{1}{2}\mathbf{a}_{d}\odot\mathbf{F}_{\mathrm{dfm}},\\
\mathbf{Y}_{2}&{}=\mathbf{a}_{c}\odot\mathbf{F}_{\mathrm{com}}-\tfrac{1}{2}\mathbf{a}_{d}\odot\mathbf{F}_{\mathrm{dfm}}.
\end{leftalign}
\label{eq:recon}
\end{equation}
The common mode enters both phases with the same sign and the differential mode with opposite signs, so the two components can be read out separately:
\begin{equation}
\mathbf{Y}_{1}-\mathbf{Y}_{2}=\mathbf{a}_{d}\odot\mathbf{F}_{\mathrm{dfm}},\qquad
\tfrac{1}{2}(\mathbf{Y}_{1}+\mathbf{Y}_{2})=\mathbf{a}_{c}\odot\mathbf{F}_{\mathrm{com}}.
\label{eq:readout}
\end{equation}
Thus,  $\mathbf{a}_{d}$ and $\mathbf{a}_{c}$ control the gains applied to the differential and common modes, respectively. Their ratio, $\mathrm{CMRR}=\mathbf{a}_{d}/\mathbf{a}_{c}$, characterizes the relative emphasis on differential features. Since $\mathbf{a}_{d}\in(1,2)$ and $\mathbf{a}_{c}\in(0,1)$, the ratio is greater than one, encouraging the network to emphasize temporal variations while attenuating shared feature responses.

\subsubsection{Bidirectional Differential Attention}
\label{sec:bida}
$\mathbf{Y}_{1}$ and $\mathbf{Y}_{2}$ are projected into queries, keys, and values, split into $N_{h}$ heads of dimension $d_{h}=D/N_{h}$, and cross-phase attention is computed in both directions:
\begin{equation}
\begin{leftalign}
\mathbf{A}_{1\to2}&{}=\mathrm{softmax}\!\Big(\tfrac{\mathbf{Q}_{1}\mathbf{K}_{2}^{\top}}{\sqrt{d_{h}}}\Big),\\
\mathbf{A}_{2\to1}&{}=\mathrm{softmax}\!\Big(\tfrac{\mathbf{Q}_{2}\mathbf{K}_{1}^{\top}}{\sqrt{d_{h}}}\Big).
\end{leftalign}
\label{eq:attn}
\end{equation}
Here, $\mathbf{A}_{1\to2}$ models cross-temporal correspondences from the pre-event features to the post-event features, whereas $\mathbf{A}_{2\to1}$ models correspondences in the reverse direction. The resulting representations provide complementary temporal evidence for the two acquisitions. Specifically, the opposite-phase evidence is fused with each phase's own feature through a gated residual:
\begin{equation}
\begin{leftalign}
\mathbf{O}_{\mathrm{add}}&{}=\mathbf{A}_{1\to2}\mathbf{V}_{2},\\
\mathbf{O}_{\mathrm{del}}&{}=\mathbf{A}_{2\to1}\mathbf{V}_{1},\\
\boldsymbol{\Gamma}_{t}&{}=\sigma\!\big(\mathbf{W}_{g}[\mathbf{Y}_{t};\mathbf{O}_{\bullet}]\big),\\
\mathbf{X}_{t}^{\prime}&{}=\mathrm{LN}\!\Big(\mathbf{W}_{o}\big(\boldsymbol{\Gamma}_{t}\odot\mathbf{O}_{\bullet}+(\mathbf{1}-\boldsymbol{\Gamma}_{t})\odot\mathbf{Y}_{t}\big)\Big),
\end{leftalign}
\label{eq:gatefusion}
\end{equation}

where $\mathbf{O}_{\bullet}=\mathbf{O}_{\mathrm{del}}$ for $t=1$ and $\mathbf{O}_{\mathrm{add}}$ for $t=2$, $\mathbf{W}_{g}\in\mathbb{R}^{D\times 2D}$, $\mathbf{W}_{o}\in\mathbb{R}^{D\times D}$, and $\boldsymbol{\Gamma}_{t}\in[0,1]^{B\times L\times D}$. Imaging perturbations produce similar bidirectional responses, causing the gates to coincide and suppressing perturbation amplification. Genuine changes produce distinct matching structures, separating the gates and preserving directional asymmetry.

\subsection{Bidirectional Spatial-Semantic Interaction Module}
\label{sec:bssi}
Although the CD and CC branches target different modalities, both describe the same surface changes and therefore constrain each other. BSSI exploits this relationship in two directions: the forward pathway transfers localized change evidence from CD to CC, directing the decoder to likely changed regions, while the reverse pathway maps linguistic semantics back to pixel features to refine the mask. 

\textbf{Forward pathway (CD$\to$CC).} The logits $\mathbf{M}$ are converted into a soft change-probability map that reweights the CD feature:
\begin{equation}
\begin{leftalign}
\boldsymbol{\Pi}&{}=\mathrm{Resize}_{h\times w}\big(\mathrm{softmax}(\mathbf{M})_{c=1}\big),\\
\mathbf{F}_{\mathrm{wt}}&{}=\mathbf{F}\odot\boldsymbol{\Pi},
\end{leftalign}
\label{eq:softweight}
\end{equation}
where $\mathrm{Resize}_{h\times w}$ bilinearly resizes the probability map to the resolution of $\mathbf{F}$, $\boldsymbol{\Pi}\in[0,1]^{B\times 1\times h\times w}$, and the product is broadcast over channels. This soft weighting amplifies responses in changed regions and suppresses those in unchanged areas, preserving low-confidence changes and uncertain boundaries. $\mathbf{F}_{\mathrm{wt}}$ is pooled at multiple scales into compact change tokens:
\begin{equation}
\begin{leftalign}
\mathbf{E}_{\mathrm{chg}}^{g}&{}=\mathrm{Proj}\big(\mathrm{AvgPool}_{g}(\mathbf{F}_{\mathrm{wt}})\big)+\boldsymbol{\rho}_{g},\quad g\in\mathcal{S},
\end{leftalign}
\label{eq:token}
\end{equation}
where each scale g produces \(g^2\) tokens, \(\mathrm{Proj}\) projects features to the decoder dimension, and \(\boldsymbol{\rho}_{g}\) denotes learnable scale-specific embeddings. For \(\mathcal{S}=\{1,2\}\), we obtain one global and four regional change tokens. The aggregated change tokens \(\mathbf{E}_{\mathrm{chg}}\) are prepended to text embeddings \(\mathbf{E}_{\mathrm{txt}}\). The change confidence is further converted into an additive attention bias. The probability map $\boldsymbol{\Pi}$ is resized to $h_{0}\times w_{0}$ by adaptive average pooling and flattened into $\bar{\boldsymbol{\Pi}}\in\mathbb{R}^{B\times L}$, then scaled by a learnable scalar $\alpha$ and added to the cross-attention scores:
\begin{equation}
\hat{\mathbf{A}}=\mathrm{softmax}\!\Big(\tfrac{\mathbf{Q}\mathbf{K}^{\top}}{\sqrt{d_{h}}}+\alpha\,\bar{\boldsymbol{\Pi}}\Big),
\label{eq:prefix}
\end{equation}
where $\mathbf{Q}$ is projected from $\mathbf{X}_{\mathrm{in}}=[\mathbf{E}_{\mathrm{chg}};\mathbf{E}_{\mathrm{txt}}]$, $\mathbf{K}$ from $\mathbf{H}_{\mathrm{vis}}$. Spatial change priors originating from CD are delivered via the prefix tokens \(\mathbf{X}_{\mathrm{in}}\) to guide CC. Meanwhile, the attention bias \(\alpha\,\bar{\boldsymbol{\Pi}}\) biases the decoder toward extracting visual cues from high-probability change regions for describing changes.

\textbf{Reverse pathway (CC$\to$CD).} Given $\mathbf{H}_{\mathrm{cc}}$, $N_{z}$ learnable semantic queries attend to the valid caption positions to aggregate semantic prototypes:
\begin{equation}
\begin{leftalign}
\mathbf{A}_{\mathrm{sem}}&{}=\mathrm{softmax}\!\Big(\tfrac{\mathbf{Q}_{\mathrm{sem}}\mathbf{H}_{\mathrm{cc}}^{\top}}{\sqrt{D}}\Big),\\
\mathbf{Z}&{}=\mathbf{A}_{\mathrm{sem}}\mathbf{H}_{\mathrm{cc}}=\{\mathbf{z}_{1},\dots,\mathbf{z}_{N_{z}}\},
\end{leftalign}
\label{eq:proto}
\end{equation}
where $\mathbf{Q}_{\mathrm{sem}}\in\mathbb{R}^{N_{z}\times D}$ are the queries. 

To assign semantics to individual locations, the CD feature is flattened into pixel features $\mathbf{f}_{i}$, and pixels and prototypes are projected into a shared matching space:
\begin{equation}
\begin{leftalign}
A_{i,k}&{}=\mathrm{softmax}_{k}\!\Big(\tfrac{\langle\mathbf{W}_{m}\mathbf{f}_{i},\,\mathbf{W}_{s}\mathbf{z}_{k}\rangle}{\sqrt{d_{m}}}\Big),\\
\mathbf{r}_{i}&{}=\sum_{k=1}^{N_{z}}A_{i,k}\,\mathbf{z}_{k},
\end{leftalign}
\label{eq:match}
\end{equation}
where $\mathbf{W}_{m}\in\mathbb{R}^{d_{m}\times C_{\mathrm{cd}}}$ and $\mathbf{W}_{s}\in\mathbb{R}^{d_{m}\times D}$ are linear projections into the matching space of dimension $d_{m}$, and $A_{i,k}$ is the soft assignment of pixel $i$ over the $N_{z}$ prototypes, normalized over $k$. The reference $\mathbf{r}_{i}$ is built directly from the original prototypes and thus stays in the CC semantic space, while different pixels may attend to different targets and change types.

The references are projected back to the CD feature dimension and fused with the visual feature through a learnable gate:
\begin{equation}
\begin{leftalign}
\mathbf{G}_{f}&{}=\sigma\!\big(\mathrm{Proj}_{\mathrm{g}}([\mathbf{F};\mathbf{R}])\big),\\
\mathbf{F}_{\mathrm{fus}}&{}=\mathbf{F}+\mathbf{G}_{f}\odot\mathbf{R},
\end{leftalign}
\label{eq:gatefuse}
\end{equation}
where $\mathbf{R}=\mathbf{W}_{r}\mathbf{r}_{i}\in\mathbb{R}^{B\times C_{\mathrm{cd}}\times h\times w}$ collects the projected references of all locations, $\mathbf{W}_{r}\in\mathbb{R}^{C_{\mathrm{cd}}\times D}$, and $\mathrm{Proj}_{\mathrm{g}}$ is a $1\times1$ projection. The refined logits are $\mathbf{M}'=\mathcal{H}_{\mathrm{seg}}(\mathbf{F}_{\mathrm{fus}})$, using the same segmentation head. The CC provides semantic references to perform semantic refinement for CD. Guided by the change caption, the learned gate adaptively injects semantic cues into CD visual features. The fused representation is then fed into the segmentation head to generate a refined change mask.

\subsection{Multitask Training Objective}
\label{sec:loss}
The CD branch is supervised by the pixel-wise cross-entropy between the refined change probabilities (from $\mathbf{M}'$) and the ground-truth mask, and the CC branch by the autoregressive negative log-likelihood of the reference caption:
\begin{align}
\mathcal{L}_{\mathrm{CD}} &= -\frac{1}{H\times W}\sum_{\substack{h=1\\w=1}}^{H,W}\sum_{j=1}^{C} y_{hw}^{(j)}\log\!\Big(p_{hw}^{(j)}\Big), \label{eq:loss_cd}\\
\mathcal{L}_{\mathrm{CC}} &= -\frac{1}{T}\sum_{t=1}^{T}\sum_{o=1}^{V} y_{t}^{(o)}\log\!\Big(p_{t}^{(o)}\Big), \label{eq:loss_cc}
\end{align}
where $C$ is the number of classes ($C=2$ for change / no change), $y_{hw}^{(j)}\in\{0,1\}$ is the one-hot ground-truth label and $p_{hw}^{(j)}$ is the predicted probability of class $j$ at pixel $(h,w)$ (computed from $\mathbf{M}'$); both losses are averaged over the batch of size $B$. For captioning, $T$ is the caption length, $V$ is the vocabulary size, $y_{t}^{(o)}\in\{0,1\}$ is the one-hot indicator of the reference word at step $t$, and
$p_{t}^{(o)}=p_{\theta}\big(w_{t}=o\mid w_{<t},\mathbf{H}_{\mathrm{vis}},\mathbf{E}_{\mathrm{chg}}\big)$,
with $\theta$ denoting the decoder parameters.

In joint training, the magnitudes of the two losses can differ considerably, so that one task may dominate the gradient. We therefore normalize each loss by its own detached value, which brings both terms to the same order of magnitude and allows change detection and change captioning to be optimized simultaneously. The total loss is
\begin{equation}
\mathcal{L}_{\mathrm{total}}=\frac{\mathcal{L}_{\mathrm{CD}}}{\mathrm{detach}(\mathcal{L}_{\mathrm{CD}})+\epsilon}+\frac{\mathcal{L}_{\mathrm{CC}}}{\mathrm{detach}(\mathcal{L}_{\mathrm{CC}})+\epsilon},
\label{eq:total}
\end{equation}
where $\mathrm{detach}(\cdot)$ denotes the operation to detach the gradient flow of the loss, and $\epsilon$ is a small positive constant that keeps each normalized term bounded when the corresponding loss approaches zero.

\textbf{Three-stage training.} To separate cross-modal representation learning from task-specific convergence, training proceeds in three stages. \emph{Stage 1:} the encoder, both branches, DABAM, and BSSI are jointly optimized with Eq.~\eqref{eq:total}. \emph{Stage 2:} the CD branch is frozen and only the CC branch is fine-tuned with $\mathcal{L}_{\mathrm{CC}}$; the change tokens and spatial attention bias remain active as fixed spatial priors. \emph{Stage 3:} the CC branch is frozen and only the CD branch is optimized with $\mathcal{L}_{\mathrm{CD}}$; the semantic reference is generated offline by the frozen CC branch, and gated semantic fusion remains active. This strategy first lets the bidirectional interaction improve the shared cross-modal representations, and then lets each branch converge toward its own objective.

\section{Experiments}
\label{sec:exp}
\subsection{Evaluation Metrics}
\label{sec:metrics}
We evaluate pixel-level localization and caption quality separately. For CD, we report Precision (P), Recall (R), F1-score, and Intersection over Union (IoU) of the change class. Given the numbers of true-positive, false-positive, and false-negative change pixels, $TP$, $FP$, and $FN$,
\begin{equation}
\begin{aligned}
P&{}=\frac{TP}{TP+FP},\qquad R=\frac{TP}{TP+FN},\\
F1&{}=\frac{2PR}{P+R},\qquad \mathrm{IoU}=\frac{TP}{TP+FP+FN}.
\end{aligned}
\label{eq:metrics}
\end{equation}

For CC, we report BLEU-$n$ ($n=1,\dots,4$) \cite{papineni2002bleu}, METEOR \cite{banerjee2005meteor}, ROUGE-L \cite{lin2004rouge}, and CIDEr-D \cite{vedantam2015cider}, computed between each generated caption and the corresponding reference captions. BLEU measures $n$-gram precision, METEOR accounts for stemming and synonym matching, ROUGE-L evaluates the longest common subsequence, and CIDEr-D weights $n$-grams by TF-IDF to emphasize informative content. Following standard convention, all CC metrics are scaled by 100 and reported as numerical scores.

\subsection{Implementation Details}
\label{sec:impl}
All experiments are conducted on GloSAR-CDC split described in Table~\ref{tab:splits}. We adopt SegFormer-MiT-B1 as the shared encoder with feature dimension $D=512$. DABAM consists of $N_{\mathrm{L}}=3$ layers with $N_h=8$ attention heads. The CC branch uses a single-layer Transformer decoder with hidden size 512 and dropout 0.1. For BSSI, the number of semantic prototypes is $N_z=16$. Models are trained with the Adam optimizer at a fixed learning rate of $1\times10^{-4}$ for both the encoder and the decoder. The per-step batch size is 32, and gradients are accumulated over two steps, giving an effective batch size of 64. The maximum caption length is 80 tokens, and the maximum number of epochs per stage is 250. Model selection is performed on the validation set. The CD branch is selected by the IoU of the change class, and the CC branch by BLEU-4. Early stopping uses a patience of 10 epochs in the joint stage, where training stops only when neither metric has improved, and a patience of 5 epochs in each fine-tuning stage. Captions are generated with greedy decoding (beam size 1) at test time. All models are implemented in PyTorch and trained on a single NVIDIA RTX A6000 GPU. 

\textbf{Compared methods.} We compare SARCDC-Net with representative methods from three groups. The CD-only group includes USSFCNet~\citep{lei2023ussfcnet}, LGPNet~\citep{liu2022lgpnet}, CFNet~\citep{wu2025cfnet}, DDLNet~\citep{ma2024ddlnet}, BIT~\citep{chen2022bit}, SNUNet~\citep{fang2022snunetcd}, STNet~\citep{ma2023stnet}, CDXLSTM~\citep{wu2025cdxlstm}, and AFCF3DNet~\citep{ye2023afcf3dnet}. The CC-only group includes MCCFormer-S/D~\citep{qiu2021describing}, RSICCformer~\citep{RSICC}, SFA-RSICC~\citep{li2026sfarsicc}, PSNet~\citep{liu2023psnet}, GSCC~\citep{GSCC}, SEN~\citep{zhou2024sen}, DGAT~\citep{dgat}, and Chg2Cap~\citep{chang2023chg2cap}. For joint CD--CC modeling, we adopt MCINet~\citep{liu2024changeagent} and LCCC~\citep{li2024lccc} as strong baselines. For a fair comparison, all methods are retrained and evaluated on GloSAR-CDC using the settings recommended in their original papers.

\subsection{Comparison with State-of-the-Art Methods}
\label{sec:sota}
Table~\ref{tab:sota} presents a quantitative comparison of the proposed SARCDC-Net against state-of-the-art methods on the GloSAR-CDC test set. For systematic evaluation, competing approaches are categorized into change detection-only (CD-only), change captioning-only (CC-only), and joint change detection and captioning (Joint CD--CC). The best and second-best results across all methods are highlighted in bold and underlined, respectively.
\begin{table*}[t]
\centering
\caption{Comparison with state-of-the-art methods on the GloSAR-CDC test set. ``--'' indicates that the method does not support the corresponding task. The best and second-best results are highlighted in bold and underlined, respectively.}
\label{tab:sota}
\small
\setlength{\tabcolsep}{4pt}
\begin{tabular}{lccccccccccc}
\toprule
& \multicolumn{4}{c}{Change detection (\%)} & \multicolumn{7}{c}{Change captioning} \\
\cmidrule(lr){2-5} \cmidrule(lr){6-12}
Method & P & R & F1 & IoU & BLEU-1 & BLEU-2 & BLEU-3 & BLEU-4 & METEOR & ROUGE-L & CIDEr-D \\
\midrule
\multicolumn{12}{l}{\textit{CD-only}}\\
USSFCNet & 69.86 & 77.88 & 73.65 & 58.30 & -- & -- & -- & -- & -- & -- & -- \\
LGPNet & 79.13 & 69.25 & 73.86 & 58.56 & -- & -- & -- & -- & -- & -- & -- \\
CFNet & 76.65 & 75.58 & 76.11 & 61.44 & -- & -- & -- & -- & -- & -- & -- \\
DDLNet & 84.04 & 74.06 & 78.74 & 64.93 & -- & -- & -- & -- & -- & -- & -- \\
BIT & 86.87 & 72.58 & 79.09 & 65.41 & -- & -- & -- & -- & -- & -- & -- \\
SNUNet & 83.19 & 75.41 & 79.11 & 65.44 & -- & -- & -- & -- & -- & -- & -- \\
STNet & 87.82 & 75.20 & 81.02 & 68.09 & -- & -- & -- & -- & -- & -- & -- \\
CDXLSTM & 88.59 & 75.51 & 81.53 & 68.81 & -- & -- & -- & -- & -- & -- & -- \\
AFCF3DNet & 86.43 & 77.32 & 81.62 & 68.95 & -- & -- & -- & -- & -- & -- & -- \\
\midrule
\multicolumn{12}{l}{\textit{CC-only}}\\
MCCFormer-S & -- & -- & -- & -- & 58.88 & 45.24 & 38.23 & 33.35 & 28.70 & 61.04 & 112.10 \\
MCCFormer-D & -- & -- & -- & -- & 67.67 & 54.47 & 45.78 & 39.78 & 30.84 & 63.19 & 117.01 \\
RSICCformer & -- & -- & -- & -- & 65.77 & 54.92 & 48.07 & 43.40 & 30.99 & 64.91 & 123.89 \\
SFA-RSICC & -- & -- & -- & -- & 68.87 & 57.19 & 49.21 & 44.22 & 31.70 & 66.72 & 138.98 \\
PSNet & -- & -- & -- & -- & 69.00 & 58.31 & 50.21 & 44.82 & 32.64 & 66.55 & 139.20 \\
GSCC & -- & -- & -- & -- & 61.59 & 52.22 & 46.25 & 42.38 & 30.31 & 65.33 & 126.55 \\
SEN & -- & -- & -- & -- & 67.44 & 55.31 & 47.39 & 41.96 & 31.42 & 65.18 & 119.76 \\
DGAT & -- & -- & -- & -- & 68.60 & 57.84 & 50.25 & 44.16 & 31.77 & 65.65 & 142.59 \\
Chg2Cap & -- & -- & -- & -- & 67.51 & 56.33 & 48.62 & 43.92 & 31.07 & 64.38 & 136.26 \\
\midrule
\multicolumn{12}{l}{\textit{Joint CD--CC}}\\
MCINet & \textbf{88.49} & 76.02 & 81.78 & 69.18 & 70.73 & 59.25 & 52.35 & 45.83 & \underline{33.16} & 66.36 & 147.57 \\
LCCC & 85.74 & \textbf{79.23} & \underline{82.35} & \underline{70.01} & \textbf{71.54} & \underline{60.86} & \underline{53.27} & \underline{46.64} & 33.07 & \underline{67.25} & \underline{154.07} \\
SARCDC-Net (Ours) & \underline{87.02} & \underline{79.20} & \textbf{82.92} & \textbf{70.83} & \underline{71.41} & \textbf{61.32} & \textbf{53.93} & \textbf{47.23} & \textbf{33.55} & \textbf{67.88} & \textbf{157.17} \\
\bottomrule
\end{tabular}
\end{table*}

For change detection, SARCDC-Net achieves the highest F1-score (82.92\%) and IoU (70.83\%) among all competing methods, demonstrating its superior overall change detection performance. Compared with AFCF3DNet, the strongest CD-only baseline, SARCDC-Net yields improvements of 1.30 and 1.88 percentage points in F1-score and IoU, respectively. In terms of recall, SARCDC-Net attains 79.20\%, ranking second among all evaluated methods and marginally trailing LCCC (79.23\%) by only 0.03 percentage points. Although MCINet attains the highest precision (88.49\%), its lower recall (76.02\%) results in inferior overall detection performance. In contrast, SARCDC-Net attains a more favorable precision-recall trade-off, outperforming MCINet by 1.14 and 1.65 percentage points in F1-score and IoU, respectively. These results suggest that SARCDC-Net provides a more effective balance between detecting actual changes and reducing false positive predictions.

For change captioning, SARCDC-Net is best on six of the seven evaluation metrics. Specifically, its BLEU-1 score of 71.41 is only 0.13 points below that of LCCC (71.54), a negligible gap in basic lexical correspondence. Compared with DGAT, the strongest CC-only baseline in terms of CIDEr-D, SARCDC-Net improves BLEU-1, BLEU-2, BLEU-3, and BLEU-4 by 2.81, 3.48, 3.68, and 3.07 points, respectively. Furthermore, it gains 1.78 points in METEOR, 2.23 points in ROUGE-L, and 14.58 points in CIDEr-D. Notably, CIDEr-D rises from 142.59 to 157.17, the metric most sensitive to informative and scene-specific content. Compared with LCCC, SARCDC-Net improves on the remaining six captioning metrics, with gains of 0.46, 0.66, 0.59, 0.48, 0.63, and 3.10 points in BLEU-2, BLEU-3, BLEU-4, METEOR, ROUGE-L, and CIDEr-D, respectively. Improvements across these complementary metrics show the effectiveness of SARCDC-Net in generating more accurate, coherent, and informative descriptions of land-cover changes.

Cross-paradigm comparisons further validate the benefits of joint optimization for change detection and captioning. Against the competing joint method MCINet, SARCDC-Net obtains 1.14\% and 1.65\% gains in F1-score and IoU, alongside consistent improvements of 1.40 in BLEU-4, 1.52 in ROUGE-L and 9.60 in CIDEr-D, showing advances in both localization and caption quality. Compared with LCCC, our model is 0.57\% higher in F1 and 0.82\% higher in IoU with comparable recall, and outperforms it on six out of seven captioning metrics, especially on CIDEr-D. Unlike CD-only and CC-only methods that tackle a single task separately, SARCDC-Net unifies both tasks in an end-to-end framework. The sustained performance gains verify the efficacy of the proposed DABAM and BSSI modules: DABAM extracts direction-sensitive change features, and BSSI enables bidirectional interaction between spatial change cues and language semantics. Together, they yield more discriminative change representations and richer captions, boosting the overall joint performance.

\subsection{Ablation Study}
To investigate the effectiveness of the proposed DABAM and BSSI modules, we conduct ablation experiments by progressively incorporating each module into the baseline model. The quantitative results are reported in Table~\ref{tab:module}.
\begin{table*}[t]
\centering
\caption{Ablation of the proposed modules on the GloSAR-CDC test set. Higher is better for all metrics. The best result in each column is highlighted in bold.}
\label{tab:module}
\small
\setlength{\tabcolsep}{4.2pt}
\begin{tabular}{lcccc ccccccc}
\toprule
& \multicolumn{4}{c}{Change detection (\%)}
& \multicolumn{7}{c}{Change captioning} \\
\cmidrule(lr){2-5}\cmidrule(lr){6-12}
Configuration & P & R & F1 & IoU & B-1 & B-2 & B-3 & B-4 & METEOR & ROUGE-L & CIDEr-D \\
\midrule
Baseline & 86.07 & 77.31 & 81.46 & 68.72 & 69.42 & 58.13 & 50.02 & 43.90 & 31.46 & 65.43 & 142.66 \\
$+$DABAM & 86.69 & 78.99 & 82.66 & 70.45 & 70.01 & 59.37 & 51.77 & 46.18 & 32.60 & 66.93 & 147.81 \\
$+$BSSI & \textbf{88.38} & 77.48 & 82.58 & 70.32 & 70.33 & 59.31 & 51.45 & 45.99 & 32.66 & 66.82 & 147.14 \\
$+$DABAM$+$BSSI (Full) & 87.02 & \textbf{79.20} & \textbf{82.92} & \textbf{70.83} & \textbf{71.41} & \textbf{61.32} & \textbf{53.93} & \textbf{47.23} & \textbf{33.55} & \textbf{67.88} & \textbf{157.17} \\
\bottomrule
\end{tabular}
\end{table*}

By incorporating DABAM, the F1-score and IoU increase from 81.46\% and 68.72\% to 82.66\% and 70.45\%, respectively. Meanwhile, recall improves from 77.31\% to 78.99\%, indicating that fewer genuine changes are overlooked. This improvement can be attributed to DABAM's differential feature enhancement and bidirectional attention mechanism, which amplify temporally inconsistent responses while suppressing common-mode features associated with imaging variations. For change captioning, DABAM improves all seven evaluation metrics, with BLEU-4 and CIDEr-D increasing by 2.28 and 5.15 points, respectively. By producing more discriminative direction-sensitive representations, DABAM provides more reliable spatial change cues and informative visual features for both tasks. With BSSI incorporated, precision increases from 86.07\% to 88.38\%, while F1-score and IoU reach 82.58\% and 70.32\%, respectively. This improvement indicates that the semantic guidance introduced by BSSI helps refine pixel-level representations and suppress ambiguous change predictions. In addition, all seven captioning metrics improve over the baseline, with METEOR and CIDEr-D increasing by 1.20 and 4.48 points, respectively. Mechanistically, BSSI establishes bidirectional information exchange: spatial change features guide semantic description, while language-derived semantic prototypes provide complementary cues for visual feature refinement. Combining the two modules yields the best overall performance, achieving an F1-score of 82.92\% and an IoU of 70.83\%, corresponding to improvements of 1.46 and 2.11 percentage points over the baseline. Recall also reaches 79.20\%, while all seven captioning metrics attain their highest values. In particular, BLEU-4 increases from 43.90 to 47.23, and CIDEr-D rises from 142.66 to 157.17. These results demonstrate the complementary roles of DABAM and BSSI: DABAM enhances the discrimination of genuine temporal changes against imaging-induced variations, whereas BSSI facilitates the bidirectional alignment of spatial change representations and linguistic semantics. Notably, their contributions to CD are not strictly additive: DABAM alone raises IoU to 70.45\%, and adding BSSI further improves it by 0.38 percentage points. In contrast, for CC, the same combination increases CIDEr-D from 147.81 to 157.17, highlighting the particular importance of cross-modal semantic interaction for generating informative change descriptions.

\subsection{Analysis of DABAM}
To further investigate the effectiveness of DABAM, we conduct a series of experiments on the GloSAR-CDC test set, including component-wise ablation experiments, parameter sensitivity analysis, and attention visualization. In the ablation experiments, frequency-domain change enhancement (FDCE), differential amplifier circuit modulation (DACM), and bidirectional differential attention (BDA) are removed individually, while the remaining network architecture is kept unchanged. The quantitative results are reported in Table~\ref{tab:dabam}.

As shown in Table~\ref{tab:dabam}, the complete DABAM achieves the best overall performance, with an F1-score of 82.92\%, an IoU of 70.83\%, a BLEU-4 score of 47.23, and a CIDEr-D score of 157.17. Removing FDCE leads to decreases of 0.36 and 0.62 percentage points in F1-score and IoU, respectively, along with reductions of 0.32 in BLEU-4 and 2.55 in CIDEr-D, indicating its effectiveness in capturing temporal variations and suppressing intensity fluctuations. Without DACM, the F1-score and IoU decrease to 82.13\% and 69.64\%, respectively, representing the largest degradation in detection performance. This points to its role in separating differential responses from shared background information. Similarly, removing BDA reduces F1-score and IoU by 0.24 and 0.34 percentage points, respectively, while BLEU-4 and CIDEr-D decrease by 0.95 and 5.44. The more pronounced degradation in captioning performance highlights the role of bidirectional differential attention in capturing temporal relationships and distinguishing change directions, thereby facilitating more accurate and informative descriptions. Overall, these results confirm that FDCE, DACM, and BDA provide complementary contributions to robust change representation and joint change detection and captioning.

\begin{figure}[width=\columnwidth,pos=t]
\centering
\rmfamily\small
\includegraphics[
    width=\columnwidth,
    trim=0 0 0 0,
    clip
]{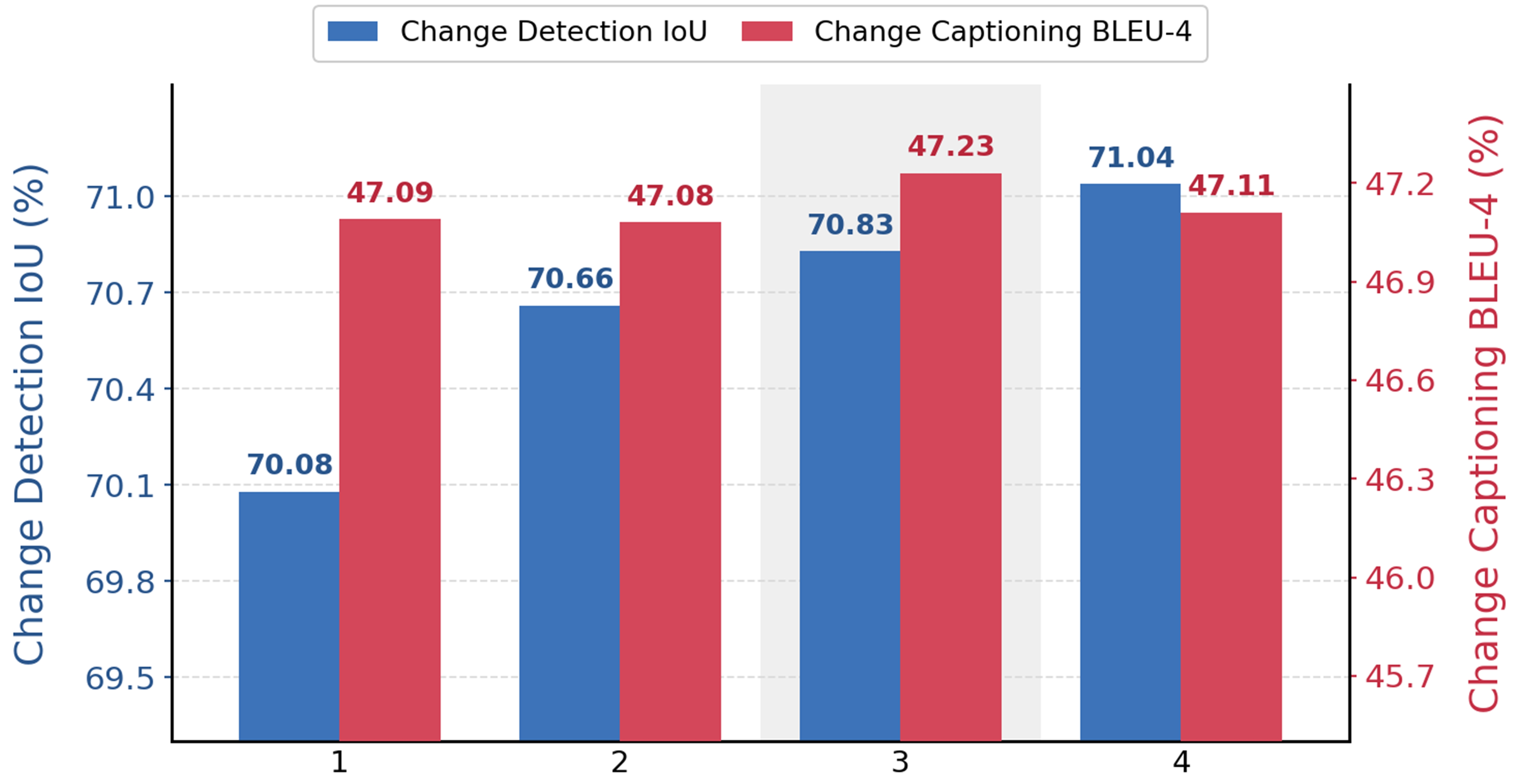}
\caption{Effect of different numbers of DABAM layers on change detection and change captioning performance.}
\label{fig:dabam_depth}
\end{figure}

We further investigate the influence of the number of stacked DABAM layers on joint CD and CC performance, as illustrated in Fig.~\ref{fig:dabam_depth}. Specifically, four configurations with 1, 2, 3, and 4 DABAM layers are evaluated. As the number of layers increases from 1 to 3, the change detection IoU improves from 70.08\% to 70.83\%, while BLEU-4 increases from 47.09 to 47.23. Stacking DABAM layers therefore progressively sharpens temporal difference representations and improves feature extraction. When the number of layers increases to 4, IoU further improves to 71.04\%, whereas BLEU-4 decreases slightly to 47.11. This suggests that deeper feature refinement benefits spatial localization but does not necessarily improve semantic representation. Considering the balance between the two tasks, we adopt three DABAM layers as the default configuration, achieving the highest BLEU-4 while maintaining a competitive IoU.
\begin{table}[h]
\centering
\caption{Analysis of different components in DABAM on the GloSAR-CDC test set. Higher is better for all metrics.}
\label{tab:dabam}
\small
\setlength{\tabcolsep}{6.5pt}
\begin{tabular}{lcccc}
\toprule
Configuration & F1 (\%) & IoU (\%) & BLEU-4 & CIDEr-D \\
\midrule
Full & 82.92 & 70.83 & 47.23 & 157.17 \\
w/o FDCE   & 82.56 & 70.21 & 46.91 & 154.62 \\
w/o DACM   & 82.13 & 69.64 & 47.06 & 155.38 \\
w/o BDA    & 82.68 & 70.49 & 46.28 & 151.73 \\
\bottomrule
\end{tabular}
\end{table}

\begin{figure}[width=\columnwidth,pos=t]
\centering
\rmfamily\small
\includegraphics[
    width=\columnwidth,
    trim=0 0 0 0,
    clip
]{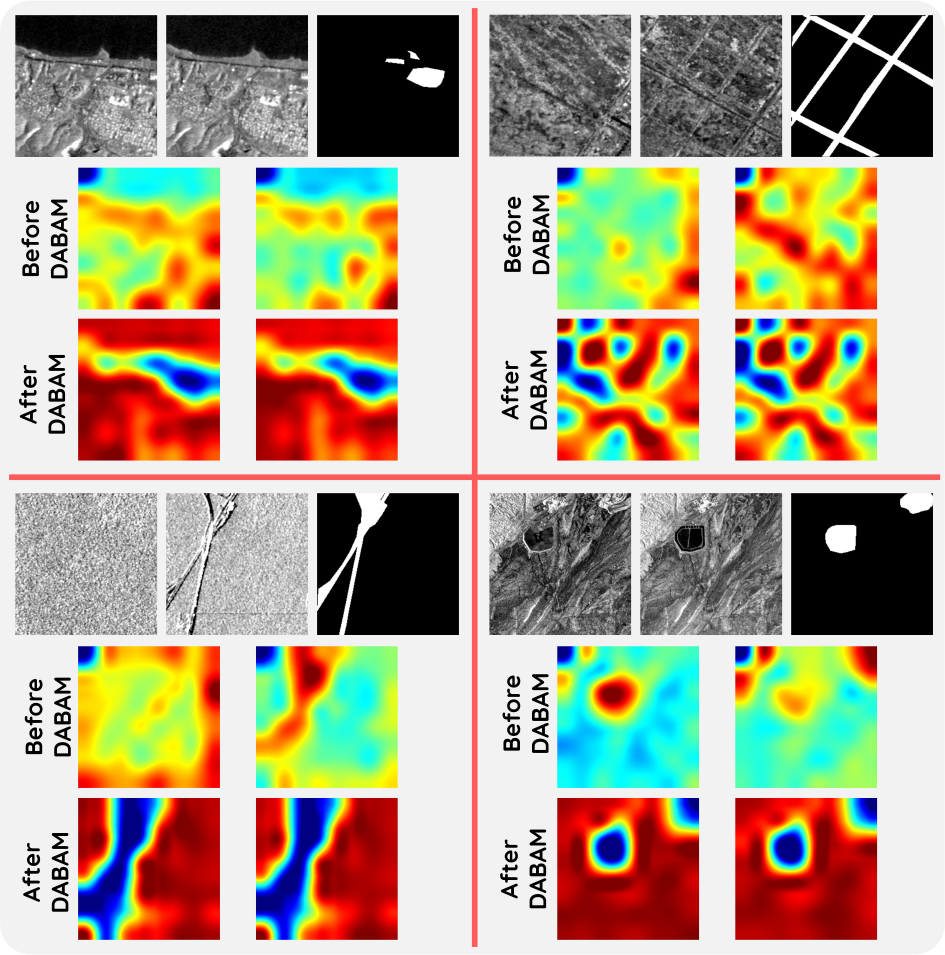}
\caption{Visualization of attention maps before and after applying DABAM. The first row in each group shows the bitemporal SAR images and the corresponding ground-truth change mask, while the second and third rows show the attention maps before and after DABAM, respectively.}
\label{fig:dabam_attention}
\end{figure}

To further examine the effect of DABAM on temporal feature representation, we visualize the attention maps before and after applying DABAM, as shown in Fig.~\ref{fig:dabam_attention}. As illustrated, the attention maps before DABAM exhibit relatively diffuse responses, with limited focus on the actual changed regions. After DABAM, the attention distributions become more structured and concentrated, highlighting salient spatial patterns associated with temporal differences. This improvement is particularly evident in regions containing distinct structural changes, where the enhanced responses provide clearer spatial localization and stronger feature discrimination. These observations suggest that DABAM effectively refines temporal attention by emphasizing informative change-related features while suppressing irrelevant background responses, thereby providing more discriminative representations for joint change detection and captioning.

Taken together, the component ablation, the depth study, and the attention visualizations give a consistent picture. The three stages of DABAM contribute in different ways to temporal feature extraction, three stacked layers strike the best balance between the two tasks, and the resulting features are visibly more concentrated on changed regions.

\subsection{Analysis of BSSI}
To evaluate the effectiveness of BSSI, we conduct two experiments on the GloSAR-CDC test set: bidirectional interaction ablation and semantic prototype sensitivity analysis. In the ablation experiments, we separately remove the CD-to-CC and CC-to-CD interaction pathways to investigate their individual contributions. The quantitative results are reported in Table~\ref{tab:bssi}.

The full configuration again gives the best F1, IoU, BLEU-4, and CIDEr-D (Table~\ref{tab:bssi}), so the two rows below it are best read as deltas. Removing the CD-to-CC pathway causes the largest drop, reducing F1-score and IoU to 82.08\% and 69.60\%, respectively, while BLEU-4 and CIDEr-D decrease to 46.33 and 151.48. This underscores how much the caption depends on spatial change guidance. Similarly, removing the CC-to-CD pathway decreases F1-score and IoU to 82.64\% and 70.42\%, respectively, so semantic feedback does refine pixel-level change representations. These results confirm that the two interaction pathways play complementary roles in promoting consistency between change localization and semantic interpretation.

\begin{figure}[width=\columnwidth,pos=t]
\centering
\rmfamily\small
\includegraphics[
    width=\columnwidth,
    trim=0 0 0 0,
    clip
]{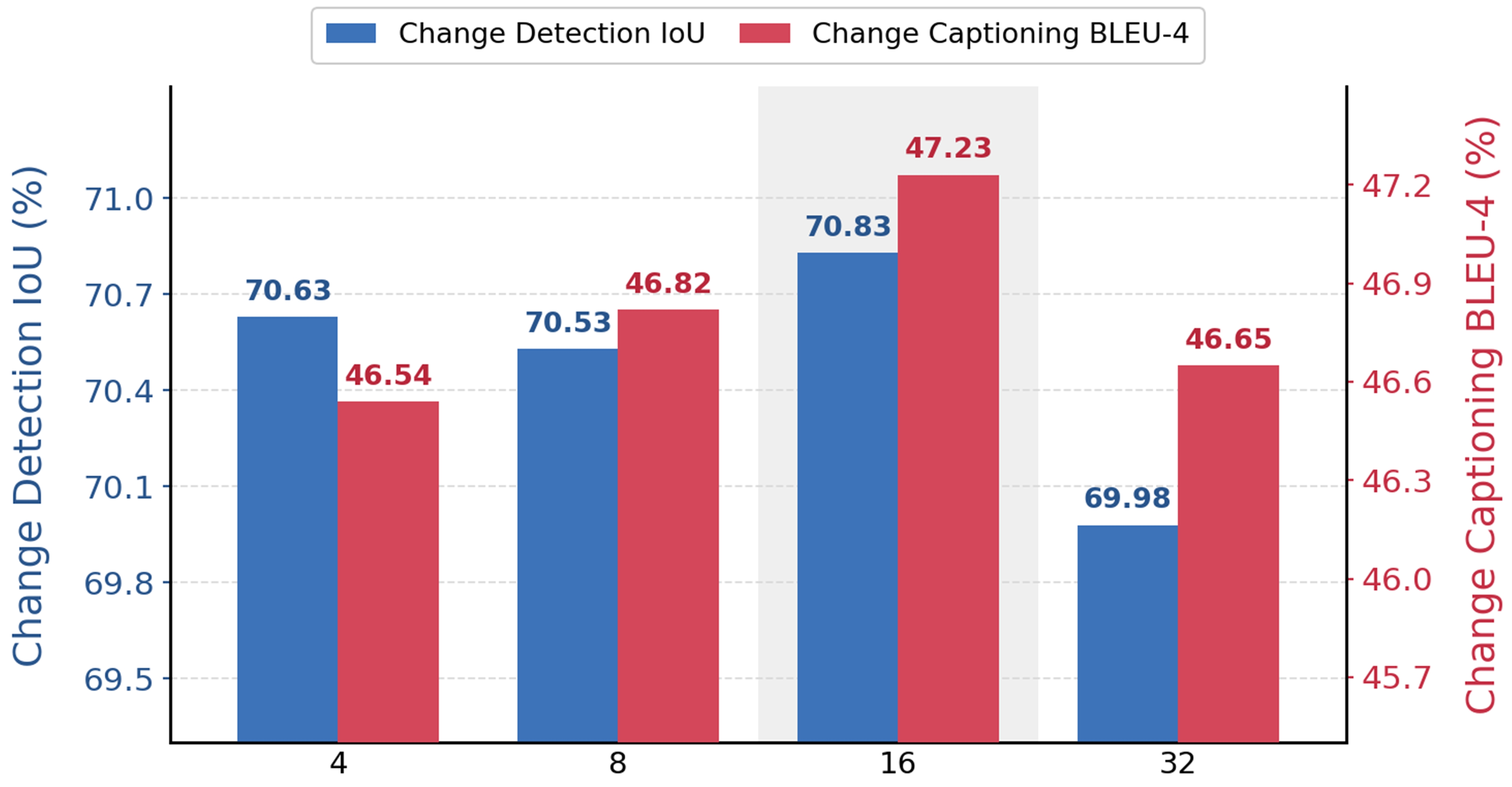}
\caption{Effect of different numbers of semantic prototypes in BSSI on change detection and change captioning performance.}
\label{fig:yuanxingN}
\end{figure}

We further investigate the influence of the number of semantic prototypes in the CC-to-CD pathway, as illustrated in Fig.~\ref{fig:yuanxingN}. Specifically, we evaluate four configurations with 4, 8, 16, and 32 prototypes. The results show that using 16 prototypes achieves the best overall performance, with an IoU of 70.83\% and a BLEU-4 score of 47.23. When the number is increased to 32, both metrics decrease, suggesting that excessive prototypes may introduce redundant semantic representations and weaken the effectiveness of pixel-wise semantic matching. Conversely, using only 4 prototypes limits the diversity of semantic information available for feature refinement. Therefore, we adopt 16 semantic prototypes as the default configuration, providing a favorable balance between semantic representation capacity and cross-task interaction.
\begin{table}[h]
\centering
\caption{Analysis of the two interaction pathways in BSSI on the GloSAR-CDC test set. Higher is better for all metrics.}
\label{tab:bssi}
\small
\setlength{\tabcolsep}{6.5pt}
\begin{tabular}{lcccc}
\toprule
Configuration & F1 (\%) & IoU (\%) & BLEU-4 & CIDEr-D \\
\midrule
w/o CD to CC & 82.08 & 69.60 & 46.33 & 151.48 \\
w/o CC to CD & 82.64 & 70.42 & 47.09 & 154.64 \\
Full     & 82.92 & 70.83 & 47.23 & 157.17 \\
\bottomrule
\end{tabular}
\end{table}

Both pathways therefore carry information that the other cannot supply: spatial guidance decides where the caption should look, and semantic feedback decides which pixel features should be trusted. Their combination is what keeps change localization and semantic description consistent.

\subsection{Category-wise Performance Analysis}
To further investigate the generalization capability of SARCDC-Net across different types of surface changes, we evaluate its performance on six change categories in the GloSAR-CDC test set. The quantitative results are reported in Table \ref{tab:category}, covering both pixel-level change detection and semantic change captioning.
\begin{table*}[t]
\centering
\caption{Category-wise performance of SARCDC-Net on the GloSAR-CDC test set. Higher is better for all metrics.}
\label{tab:category}
\small
\setlength{\tabcolsep}{4.2pt}
\begin{tabular}{lcccc ccccccc}
\toprule
& \multicolumn{4}{c}{Change detection (\%)}
& \multicolumn{7}{c}{Change captioning} \\
\cmidrule(lr){2-5}\cmidrule(lr){6-12}
Category & P & R & F1 & IoU & B-1 & B-2 & B-3 & B-4 & METEOR & ROUGE-L & CIDEr-D \\
\midrule
Industrial & 87.97 & 81.08 & 84.38 & 72.99 & 74.32 & 65.42 & 58.98 & 54.05 & 37.12 & 73.19 & 169.71 \\
Transport & 89.78 & 74.76 & 81.58 & 68.90 & 69.55 & 58.02 & 49.80 & 43.64 & 32.02 & 66.00 & 148.03 \\
Urban & 82.33 & 78.13 & 80.18 & 66.91 & 68.74 & 58.15 & 50.28 & 43.91 & 31.82 & 64.37 & 138.06 \\
Disaster & 89.86 & 87.93 & 88.89 & 79.99 & 75.57 & 66.22 & 59.37 & 53.81 & 35.46 & 66.86 & 162.28 \\
Ecology & 82.11 & 65.06 & 72.60 & 56.98 & 65.41 & 53.48 & 45.13 & 39.20 & 30.26 & 65.22 & 138.86 \\
Coastal & 82.06 & 87.93 & 84.90 & 73.76 & 73.04 & 62.16 & 53.93 & 47.53 & 33.88 & 66.33 & 150.95 \\
\bottomrule
\end{tabular}
\end{table*}

For change detection, performance varies considerably across categories. Disaster records the strongest results, with an F1-score of 88.89\%, an IoU of 79.99\%, a precision of 89.86\%, and a recall of 87.93\%, reflecting a well-balanced trade-off between sensitivity and false-alarm suppression. Coastal also performs strongly (84.90\% F1-score, 73.76\% IoU, and 87.93\% recall), followed by Industrial (84.38\% F1-score and 72.99\% IoU). Transport and Urban attain moderate IoUs of 68.90\% and 66.91\%, respectively. Ecology poses the greatest challenge, yielding an F1-score of 72.60\% and an IoU of 56.98\%. Ecological transitions typically exhibit complex spatial patterns and subtle temporal backscatter variations in SAR imagery, making genuine changes harder to separate from background fluctuations.

For change captioning, category-dependent trends also emerge. Industrial records the highest scores on four metrics: BLEU-4 (54.05), METEOR (37.12), ROUGE-L (73.19), and CIDEr-D (169.71), which points to strong lexical consistency and informative semantic descriptions. Disaster leads in BLEU-1 (75.57), BLEU-2 (66.22), and BLEU-3 (59.37), effectively capturing core disaster-related semantics. Coastal remains competitive, with a BLEU-4 of 47.53 and a CIDEr-D of 150.95. Conversely, Ecology records lower scores across most captioning metrics, notably BLEU-4 (39.20) and METEOR (30.26), mirroring its lower localization accuracy. Urban also shows relatively low ROUGE-L (64.37) and CIDEr-D (138.06), reflecting the difficulty of generating sequence-consistent and discriminative descriptions in dense built-up scenes.

Across the six categories, SARCDC-Net performs particularly well on Disaster and Coastal for localization and on Industrial for captioning, whereas Ecology remains challenging for both tasks. These disparities underscore the varying complexity of SAR-observed surface changes and highlight the value of jointly evaluating pixel-level localization and semantic description.

\subsection{Qualitative Comparison}
\label{sec:qual}
\begin{figure*}[t]
\centering
\includegraphics[width=\linewidth]{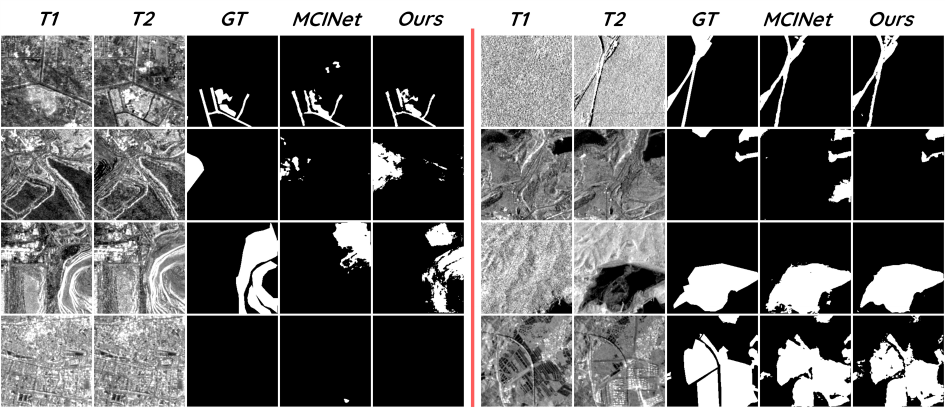}
\caption{Qualitative comparison of change masks on the GloSAR-CDC test set. From left to right in each group: T1, T2, ground truth (GT), MCINet, and SARCDC-Net (Ours).}
\label{fig:qual_mask}
\end{figure*}

\begin{figure*}[t]
\centering
\includegraphics[width=\linewidth]{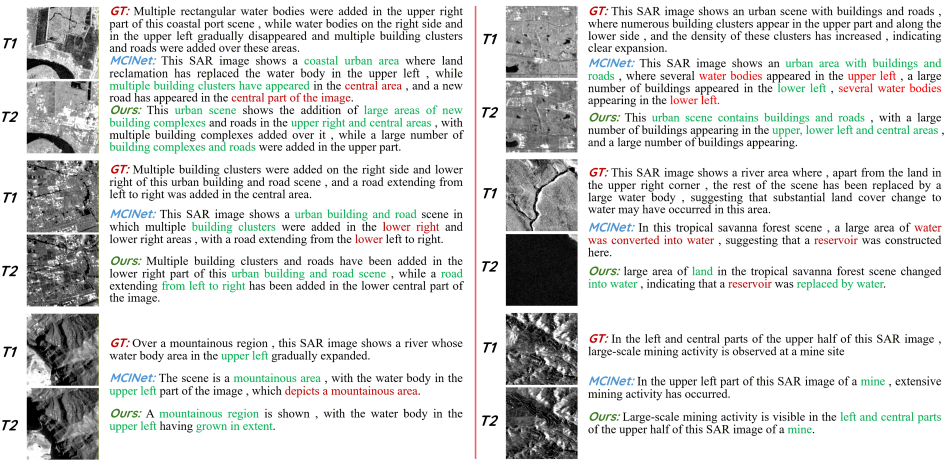}
\caption{Qualitative comparison of change captions. Green marks keywords consistent with the GT, whereas red indicates inaccuracies.}
\label{fig:qual_cap}
\end{figure*}

We compare SARCDC-Net with the joint baseline MCINet on representative test samples, including pixel-level change masks (Fig.~\ref{fig:qual_mask}) and generated captions (Fig.~\ref{fig:qual_cap}).

As shown in Fig.~\ref{fig:qual_mask}, the two methods differ in spatial completeness, structural consistency, and false-positive responses. In the second and third samples of the left group, which contain large irregular changed regions, MCINet produces scattered or incomplete predictions, whereas SARCDC-Net better preserves the overall shapes and spatial continuity of the GT. In the right group, both methods recover the main trajectory of the narrow changed structure and the dominant water-related change. However, MCINet generates additional responses outside the target region in the second sample, while SARCDC-Net provides a more consistent prediction. Furthermore, in the nearly unchanged fourth sample of the left group, MCINet produces an isolated false positive, which is largely suppressed by SARCDC-Net. These results suggest that SARCDC-Net better captures spatially complex changes while reducing spurious responses, consistent with the intended role of DABAM in enhancing temporal change cues and suppressing imaging-induced pseudo-changes.

Fig.~\ref{fig:qual_cap} further compares the generated captions in terms of object identification, spatial localization, and change direction. In the first coastal-port example, MCINet incorrectly describes land reclamation and misplaces newly added buildings and roads, whereas SARCDC-Net more accurately identifies their locations in the upper-right and central areas. However, it does not fully capture the disappearance of water bodies. In the second urban example, SARCDC-Net better localizes newly added building clusters and describes the left-to-right orientation of the newly constructed road, while MCINet produces location and orientation errors. In the third example, SARCDC-Net explicitly identifies the expansion of a river in the upper-left mountainous region, whereas MCINet mainly describes the scene without recognizing the temporal change. Similar differences can be observed in the right group. In the first urban example, MCINet introduces unsupported water-body descriptions, while SARCDC-Net focuses more accurately on the distribution of buildings and roads, although it does not explicitly describe the increased building density. In the second example, SARCDC-Net correctly identifies the land-to-water transition, whereas MCINet reverses the change direction. Nevertheless, SARCDC-Net still introduces an unsupported reservoir interpretation, indicating that semantic hallucination remains possible when SAR observations provide limited visual evidence. In the final mining example, SARCDC-Net more accurately describes the spatial extent of mining activity across the left and central parts of the upper region, while MCINet restricts it to the upper-left area.

Overall, SARCDC-Net produces more spatially coherent change masks and more accurate change descriptions than MCINet in the selected examples. Its advantages are reflected in better preservation of irregular changed regions, fewer spurious responses, and improved identification of changed objects, spatial locations, and temporal transitions. Nevertheless, incomplete descriptions of simultaneous changes and unsupported scene-level interpretations remain challenging. These qualitative results further support the effectiveness of DABAM and BSSI in enhancing spatial and semantic representations for joint SAR change understanding.

\section{Conclusion}\label{sec:conclusion}
In this paper, we present GloSAR-CDC, a global-scale benchmark for joint SAR CD and CC. The benchmark comprises 10,898 bi-temporal Sentinel-1 image pairs, 54,490 English-language change captions, and corresponding pixel-level change masks. By establishing explicit correspondences among bi-temporal SAR observations, spatial change regions, and semantic descriptions, GloSAR-CDC provides a unified data foundation for investigating both the localization and semantic interpretation of surface changes in SAR imagery. Building upon this benchmark, we propose SARCDC-Net, a unified framework that facilitates collaborative learning between CD and CC. Specifically, the proposed DABAM progressively enhances frequency-domain change information, suppresses common-mode disturbances, and captures direction-sensitive temporal variations, thereby improving the discrimination between genuine surface changes and imaging-induced pseudo-changes. In addition, the BSSI module establishes complementary information exchange between the two tasks. It employs spatial change information to guide caption generation and leverages language-derived semantic knowledge to refine pixel-level change representations, promoting consistency between change localization and semantic interpretation.

Extensive experiments on GloSAR-CDC demonstrate the effectiveness of the proposed framework. SARCDC-Net achieves an F1-score of 82.92\% and an IoU of 70.83\% for change detection, together with a BLEU-4 score of 47.23 and a CIDEr-D score of 157.17 for change captioning, outperforming the compared joint learning methods on most evaluation metrics. Furthermore, ablation studies and parameter sensitivity experiments validate the complementary contributions of DABAM and BSSI, demonstrating the benefits of combining SAR-specific change representation enhancement with bidirectional cross-task interaction.

Despite these promising results, challenges remain in accurately interpreting complex change patterns and generating reliable descriptions when SAR observations exhibit ambiguous or weakly distinguishable changes. Future work will therefore focus on improving the robustness of change representations under challenging imaging conditions, enhancing semantic reasoning for complex and ambiguous change patterns, and further expanding the diversity of the benchmark to support more comprehensive evaluation. We believe that GloSAR-CDC and SARCDC-Net can provide useful resources and methodological insights for advancing joint change localization and semantic understanding in SAR remote sensing.

\section*{Declaration of competing interest}
The authors declare that they have no known competing financial interests or personal relationships that could have appeared to influence the work reported in this paper.

\section*{Acknowledgments}
This work was supported by the National Natural Science Foundation of China under Grant 62671217.

\bibliographystyle{cas-model2-names}
\bibliography{cas-refs}

@article{he2023cross,
  title={Cross-modal change detection flood extraction based on convolutional neural network},
  author={He, Xiaoning and Zhang, Shuangcheng and Xue, Bowei and Zhao, Tong and Wu, Tong},
  journal={International Journal of Applied Earth Observation and Geoinformation},
  volume={117},
  pages={103197},
  year={2023}
}

@article{SARLANG,
  title={{SARLANG-1M}: A Benchmark for Vision-Language Modeling in {SAR} Image Understanding},
  author={Wei, Yimin and others},
  journal={arXiv preprint arXiv:2504.03254},
  year={2025}
}

@article{SAR-TEXT,
  title={{SAR-TEXT}: A Large-Scale {SAR} Image-Text Dataset Built with {SAR-Narrator} and Progressive Transfer Learning},
  author={Cheng, Xinjun and others},
  journal={arXiv preprint arXiv:2507.18743},
  year={2025}
}

@article{zhang2026fsar,
  title={FSAR-Cap: A fine-grained two-stage annotated dataset for SAR image captioning},
  author={Zhang, Jinqi and Cong, Linhao and Zhuang, Di and Zhang, Lamei and Zou, Bin},
  journal={IEEE Geoscience and Remote Sensing Letters},
  year={2026},
  publisher={IEEE}
}

@article{jiang2022survey,
  author  = {Jiang, Hongda and Peng, Mei and Zhong, Yanfei and Xie, Haifeng and Hao, Zhenxin and Lin, Jingfeng and Ma, Xiaoyan and Hu, Xin},
  title   = {A survey on deep learning-based change detection from high-resolution remote sensing images},
  journal = {Remote Sensing},
  volume  = {14},
  number  = {7},
  pages   = {1552},
  year    = {2022}
}

@article{hoxha2022changecaptioning,
  author  = {Hoxha, Genc and Chouaf, Seloua and Melgani, Farid and Smara, Youcef},
  title   = {Change captioning: A new paradigm for multitemporal remote sensing image analysis},
  journal = {IEEE Transactions on Geoscience and Remote Sensing},
  volume  = {60},
  pages   = {1--14},
  year    = {2022}
}

@article{li2024lccc,
  author  = {Li, Huafeng and Zhang, Yamin and Tu, Yunbin and Zhang, Yafei and Wang, Wen and Li, Liang},
  title   = {Learning to change by critique and correction: A synergistic framework for remote sensing change detection and captioning},
  journal = {IEEE Transactions on Image Processing},
  volume  = {35},
  pages   = {7783--7798},
  year    = {2026}
}

@article{liu2022levircc,
  author  = {Liu, Chenyang and Zhao, Rui and Chen, Hao and Zou, Zhengxia and Shi, Zhenwei},
  title   = {Remote sensing image change captioning with dual-branch transformers: A new method and a large scale dataset},
  journal = {IEEE Transactions on Geoscience and Remote Sensing},
  volume  = {60},
  pages   = {1--20},
  year    = {2022}
}

@article{shi2024ctmtnet,
  author  = {Shi, Jingye and Zhang, Mengge and Hou, Yuewu and Zhi, Ruicong and Liu, Jiqiang},
  title   = {A multitask network and two large-scale datasets for change detection and captioning in remote sensing images},
  journal = {IEEE Transactions on Geoscience and Remote Sensing},
  volume  = {62},
  pages   = {1--17},
  year    = {2024}
}

@article{karaca2025secondcc,
  author  = {Karaca, Ali Can and Ozelbas, Enes and Berber, Saadettin and Karimli, Orkhan and Yildirim, Turabi and Amasyali, Mehmet Fatih},
  title   = {Robust change captioning in remote sensing: {SECOND-CC} dataset and {MModalCC} framework},
  journal = {IEEE Journal of Selected Topics in Applied Earth Observations and Remote Sensing},
  volume  = {18},
  pages   = {21494--21513},
  year    = {2025}
}

@article{tuzlupinar2025mosaic,
  author  = {Tuzlupinar, Busra and Ozelbas, Enes and Amasyali, Mehmet Fatih and Karaca, Ali Can},
  title   = {Introducing {MOSAIC-SEN2-CC}: A multispectral dataset and adaptation framework for remote sensing change captioning},
  journal = {IEEE Journal of Selected Topics in Applied Earth Observations and Remote Sensing},
  volume  = {18},
  pages   = {25410--25444},
  year    = {2025}
}

@inproceedings{bonafilia2020sen1floods11,
  author    = {Bonafilia, Derrick and Tellman, Beth and Anderson, Tyler and Issenberg, Erica},
  title     = {{Sen1Floods11}: A georeferenced dataset to train and test deep learning flood algorithms for {Sentinel-1}},
  booktitle = {Proceedings of the IEEE/CVF Conference on Computer Vision and Pattern Recognition Workshops (CVPRW)},
  pages     = {835--845},
  year      = {2020}
}

@article{dubaicc,
  title={Change captioning: A new paradigm for multitemporal remote sensing image analysis},
  author={Hoxha, Genc and Chouaf, Seloua and Melgani, Farid and Smara, Youcef},
  journal={IEEE Transactions on Geoscience and Remote Sensing},
  volume={60},
  pages={1--14},
  year={2022}
}

@article{schmitt2019sen12ms,
  author  = {Schmitt, Michael and Hughes, Lloyd Haydn and Qiu, Chunping and Zhu, Xiao Xiang},
  title   = {{SEN12MS}: A curated dataset of georeferenced multi-spectral {Sentinel-1/2} imagery for deep learning and data fusion},
  journal = {ISPRS Annals of the Photogrammetry, Remote Sensing and Spatial Information Sciences},
  volume  = {IV-2/W7},
  pages   = {153--160},
  year    = {2019}
}

@article{ealydata,
  title={Deep learning-based change detection in remote sensing images: A review},
  author={Shafique, Ayesha and Cao, Guo and Khan, Zia and Asad, Muhammad and Aslam, Muhammad},
  journal={Remote Sensing},
  volume={14},
  number={4},
  pages={871},
  year={2022}
}

@article{chen2026rscc,
  title={Rscc: A large-scale remote sensing change caption dataset for disaster events},
  author={Chen, Zhenyuan and Wang, Chenxi and Zhang, Ningyu and Zhang, Feng},
  journal={Advances in Neural Information Processing Systems},
  volume={38},
  year={2026}
}

@article{schmitt2018sen1,
  title={The SEN1-2 dataset for deep learning in SAR-optical data fusion},
  author={Schmitt, Michael and Hughes, Lloyd Haydn and Zhu, Xiao Xiang},
  journal={arXiv preprint arXiv:1807.01569},
  year={2018}
}

@article{li2026describeearth,
  author  = {Li, Kaiyu and Jiang, Zixuan and Cao, Xiangyong and Wang, Jiayu and Xiao, Yuchen and Yao, Jing and Wu, Chen and Meng, Deyu and Wang, Zhi},
  title   = {{DescribeEarth}: Detailed localized captioning for remote sensing images},
  journal = {ISPRS Journal of Photogrammetry and Remote Sensing},
  volume  = {242},
  pages   = {860--872},
  year    = {2026}
}

@inproceedings{malila1980cva,
  author    = {Malila, William A.},
  title     = {Change vector analysis: An approach for detecting forest changes with {Landsat}},
  booktitle = {LARS Symposia},
  pages     = {385},
  year      = {1980}
}

@article{nielsen1998mad,
  author  = {Nielsen, Allan Aasbjerg and Conradsen, Knut and Simpson, James J.},
  title   = {Multivariate alteration detection ({MAD}) and {MAF} postprocessing in multispectral, bitemporal image data: New approaches to change detection studies},
  journal = {Remote Sensing of Environment},
  volume  = {64},
  number  = {1},
  pages   = {1--19},
  year    = {1998}
}

@inproceedings{daudt2018fcsiam,
  author    = {Daudt, Rodrigo Caye and Le Saux, Bertrand and Boulch, Alexandre},
  title     = {Fully convolutional siamese networks for change detection},
  booktitle = {IEEE International Conference on Image Processing (ICIP)},
  pages     = {4063--4067},
  year      = {2018}
}

@article{fang2022snunetcd,
  author  = {Fang, Sheng and Li, Kaiyu and Shao, Jinyuan and Li, Zhe},
  title   = {{SNUNet-CD}: A densely connected {Siamese} network for change detection of {VHR} images},
  journal = {IEEE Geoscience and Remote Sensing Letters},
  volume  = {19},
  pages   = {1--5},
  year    = {2022}
}

@article{zhang2020dsifn,
  author  = {Zhang, Chenxiao and Yue, Peng and Tapete, Deodato and Jiang, Liang and Shangguan, Boyi and Huang, Li and Liu, Guangchao},
  title   = {A deeply supervised image fusion network for change detection in high resolution bi-temporal remote sensing images},
  journal = {ISPRS Journal of Photogrammetry and Remote Sensing},
  volume  = {166},
  pages   = {183--200},
  year    = {2020}
}

@article{chen2020stanet,
  author  = {Chen, Hao and Shi, Zhenwei},
  title   = {A spatial-temporal attention-based method and a new dataset for remote sensing image change detection},
  journal = {Remote Sensing},
  volume  = {12},
  number  = {10},
  pages   = {1662},
  year    = {2020}
}

@article{chen2022bit,
  author  = {Chen, Hao and Qi, Zipeng and Shi, Zhenwei},
  title   = {Remote sensing image change detection with transformers},
  journal = {IEEE Transactions on Geoscience and Remote Sensing},
  volume  = {60},
  pages   = {1--14},
  year    = {2022}
}

@inproceedings{bandara2022changeformer,
  author    = {Bandara, Wele Gedara Chaminda and Patel, Vishal M.},
  title     = {A transformer-based {Siamese} network for change detection},
  booktitle = {IEEE International Geoscience and Remote Sensing Symposium (IGARSS)},
  pages     = {207--210},
  year      = {2022}
}

@article{zhang2025cdmamba,
  author  = {Zhang, Hao and Yang, Yu and Lin, Jiaqiu and Li, Hong},
  title   = {{CDMamba}: Remote sensing image change detection with {Mamba}},
  journal = {IEEE Geoscience and Remote Sensing Letters},
  volume  = {22},
  pages   = {1--5},
  year    = {2025}
}

@article{saleh2024damnet,
  author  = {Saleh, Tamer and Weng, Xinyi and Holail, Sherif and Hao, Chen and Xia, Gui-Song},
  title   = {{DAM-Net}: Flood detection from {SAR} imagery using differential attention metric-based vision transformers},
  journal = {ISPRS Journal of Photogrammetry and Remote Sensing},
  volume  = {212},
  pages   = {440--453},
  year    = {2024}
}

@inproceedings{ma2024ddlnet,
  author    = {Ma, Xiaowen and Yang, Jiawei and Che, Rong and Zhang, Huanting and Zhang, Wei},
  title     = {{DDLNet}: Boosting remote sensing change detection with dual-domain learning},
  booktitle = {IEEE International Conference on Multimedia and Expo (ICME)},
  year      = {2024}
}

@article{li2024intertemporal,
  author  = {Li, Yunlong and Zhang, Xiangrong and Cheng, Xu and Chen, Peng and Jiao, Licheng},
  title   = {Intertemporal interaction and symmetric difference learning for remote sensing image change captioning},
  journal = {IEEE Transactions on Geoscience and Remote Sensing},
  volume  = {62},
  pages   = {1--13},
  year    = {2024}
}

@inproceedings{chouaf2021captioning,
  author    = {Chouaf, Seloua and Hoxha, Genc and Smara, Youcef and Melgani, Farid},
  title     = {Captioning changes in bi-temporal remote sensing images},
  booktitle = {IEEE International Geoscience and Remote Sensing Symposium (IGARSS)},
  pages     = {2891--2894},
  year      = {2021}
}

@article{chang2023chg2cap,
  author  = {Chang, Shizhen and Ghamisi, Pedram},
  title   = {Changes to captions: An attentive network for remote sensing change captioning},
  journal = {IEEE Transactions on Image Processing},
  volume  = {32},
  pages   = {6047--6060},
  year    = {2023}
}

@inproceedings{liu2023psnet,
  author    = {Liu, Chenyang and Yang, Jiaqi and Qi, Zipeng and Zou, Zhengxia and Shi, Zhenwei},
  title     = {Progressive scale-aware network for remote sensing image change captioning},
  booktitle = {IEEE International Geoscience and Remote Sensing Symposium (IGARSS)},
  pages     = {6668--6671},
  year      = {2023}
}

@article{liu2023promptcc,
  author  = {Liu, Chenyang and Zhao, Rui and Chen, Jianqi and Qi, Zipeng and Zou, Zhengxia and Shi, Zhenwei},
  title   = {A decoupling paradigm with prompt learning for remote sensing image change captioning},
  journal = {IEEE Transactions on Geoscience and Remote Sensing},
  volume  = {61},
  pages   = {1--18},
  year    = {2023}
}

@inproceedings{xu2024mfrnet,
  author    = {Xu, Kai and Han, Yi and Yang, Rui and Ye, Xin and Guo, Yu and Xing, Hui and Wang, Shuo},
  title     = {{MFRNet}: A new multi-scale feature refining method for remote sensing image change captioning},
  booktitle = {IEEE International Geoscience and Remote Sensing Symposium (IGARSS)},
  pages     = {7119--7123},
  year      = {2024}
}

@article{liu2024rscama,
  author  = {Liu, Chenyang and Chen, Keyan and Chen, Bowen and Zhang, Haotian and Zou, Zhengxia and Shi, Zhenwei},
  title   = {{RSCaMa}: Remote sensing image change captioning with state space model},
  journal = {IEEE Geoscience and Remote Sensing Letters},
  volume  = {21},
  pages   = {1--5},
  year    = {2024}
}

@article{zou2025fstnet,
  author  = {Zou, Shuo and Wei, Yu and Xie, Yu and Luan, Xinyu},
  title   = {Frequency-spatial-temporal domain fusion network for remote sensing image change captioning},
  journal = {Remote Sensing},
  volume  = {17},
  number  = {8},
  pages   = {1463},
  year    = {2025}
}

@article{yang2025kcif,
  author  = {Yang, Chen and Li, Zhao and Jiao, Hong and Gao, Zhi and Zhang, Liangpei},
  title   = {Enhancing perception of key changes in remote sensing image change captioning},
  journal = {IEEE Transactions on Image Processing},
  volume  = {34},
  pages   = {7378--7390},
  year    = {2025}
}

@article{liu2024changeagent,
  author  = {Liu, Chenyang and Chen, Keyan and Zhang, Haotian and Qi, Zipeng and Zou, Zhengxia and Shi, Zhenwei},
  title   = {Change-Agent: Toward interactive comprehensive remote sensing change interpretation and analysis},
  journal = {IEEE Transactions on Geoscience and Remote Sensing},
  volume  = {62},
  pages   = {1--16},
  year    = {2024}
}

@inproceedings{deng2025changechat,
  author    = {Deng, Pei and Zhou, Weikang and Wu, Huayi},
  title     = {{ChangeChat}: An interactive model for remote sensing change analysis via multimodal instruction tuning},
  booktitle = {IEEE International Conference on Acoustics, Speech and Signal Processing (ICASSP)},
  year      = {2025}
}

@inproceedings{liu2024pix4cap,
  author    = {Liu, Chenyang and Chen, Keyan and Qi, Zipeng and Liu, Zhaoxu and Zhang, Haotian and Zou, Zhengxia and Shi, Zhenwei},
  title     = {Pixel-level change detection pseudo-label learning for remote sensing change captioning},
  booktitle = {IEEE International Geoscience and Remote Sensing Symposium (IGARSS)},
  pages     = {8405--8408},
  year      = {2024}
}

@article{zhu2024semanticcc,
  author  = {Zhu, Yuzhen and Li, Liang and Chen, Keyan and Liu, Chenyang and Zhou, Feng and Shi, Zhenwei},
  title   = {{Semantic-CC}: Boosting remote sensing image change captioning via foundational knowledge and semantic guidance},
  journal = {IEEE Transactions on Geoscience and Remote Sensing},
  volume  = {62},
  pages   = {1--16},
  year    = {2024}
}

@inproceedings{xie2021segformer,
  author    = {Xie, Enze and Wang, Wenhai and Yu, Zhiding and Anandkumar, Anima and Alvarez, Jose M. and Luo, Ping},
  title     = {{SegFormer}: Simple and efficient design for semantic segmentation with transformers},
  booktitle = {Advances in Neural Information Processing Systems (NeurIPS)},
  volume    = {34},
  pages     = {12077--12090},
  year      = {2021}
}

@inproceedings{papineni2002bleu,
  author    = {Papineni, Kishore and Roukos, Salim and Ward, Todd and Zhu, Wei-Jing},
  title     = {{BLEU}: A method for automatic evaluation of machine translation},
  booktitle = {Proceedings of the 40th Annual Meeting of the Association for Computational Linguistics (ACL)},
  pages     = {311--318},
  year      = {2002}
}

@inproceedings{banerjee2005meteor,
  author    = {Banerjee, Satanjeev and Lavie, Alon},
  title     = {{METEOR}: An automatic metric for {MT} evaluation with improved correlation with human judgments},
  booktitle = {Proceedings of the ACL Workshop on Intrinsic and Extrinsic Evaluation Measures for Machine Translation and/or Summarization},
  pages     = {65--72},
  year      = {2005}
}

@inproceedings{lin2004rouge,
  author    = {Lin, Chin-Yew},
  title     = {{ROUGE}: A package for automatic evaluation of summaries},
  booktitle = {Proceedings of the Text Summarization Branches Out Workshop},
  pages     = {74--81},
  year      = {2004}
}

@inproceedings{vedantam2015cider,
  author    = {Vedantam, Ramakrishna and Zitnick, C. Lawrence and Parikh, Devi},
  title     = {{CIDEr}: Consensus-based image description evaluation},
  booktitle = {IEEE Conference on Computer Vision and Pattern Recognition (CVPR)},
  pages     = {4566--4575},
  year      = {2015}
}

@article{lei2023ussfcnet,
  author  = {Lei, Tao and Geng, Xixi and Ning, Hailong and Lv, Zhiyong and Gong, Maoguo and Jin, Yaqi and Nandi, Asoke K.},
  title   = {Ultralightweight spatial-spectral feature cooperation network for change detection in remote sensing images},
  journal = {IEEE Transactions on Geoscience and Remote Sensing},
  volume  = {61},
  pages   = {1--14},
  year    = {2023}
}

@article{liu2022lgpnet,
  author  = {Liu, Tongfei and Gong, Maoguo and Lu, Di and Zhang, Qingfu and Zheng, Hanhong and Jiang, Fenlong and Zhang, Mingyang},
  title   = {Building change detection for {VHR} remote sensing images via local-global pyramid network and cross-task transfer learning strategy},
  journal = {IEEE Transactions on Geoscience and Remote Sensing},
  volume  = {60},
  pages   = {1--17},
  year    = {2022}
}

@article{wu2025cfnet,
  author  = {Wu, Fan and Dong, Sijun and Meng, Xiaoliang},
  title   = {{CFNet}: Optimizing remote sensing change detection through content-aware enhancement},
  year    = {2025}
}

@inproceedings{ma2023stnet,
  author    = {Ma, Xiaowen and Yang, Jiawei and Hong, Tingfeng and Ma, Mengting and Zhao, Ziyan and Feng, Tian and Zhang, Wei},
  title     = {{STNet}: Spatial and temporal feature fusion network for change detection in remote sensing images},
  booktitle = {IEEE International Conference on Multimedia and Expo (ICME)},
  year      = {2023},
  note      = {arXiv:2304.11422}
}

@article{wu2025cdxlstm,
  author  = {Wu, Zhenkai and Ma, Xiaowen and Lian, Rongrong and others},
  title   = {{CDxLSTM}: Boosting remote sensing change detection with extended long short-term memory},
  journal = {IEEE Geoscience and Remote Sensing Letters},
  year    = {2025}
}

@article{ye2023afcf3dnet,
  author  = {Ye, Yong and Wang, Mengmeng and Zhou, Liang and others},
  title   = {Adjacent-level feature cross-fusion with {3D} {CNN} for remote sensing image change detection},
  journal = {arXiv preprint arXiv:2302.05109},
  year    = {2023},
}

@article{zhou2024sen,
  author  = {Zhou, Qing and Gao, Jun and Yuan, Yuan and Wang, Qi},
  title   = {Single-stream extractor network with contrastive pre-training for remote-sensing change captioning},
  journal = {IEEE Transactions on Geoscience and Remote Sensing},
  volume  = {62},
  pages   = {1--14},
  year    = {2024}
}

@ARTICLE{bazi2006logratio,
  author  = {Bazi, Y. and Bruzzone, L. and Melgani, F.},
  title   = {Automatic identification of the number and values of decision thresholds in the log-ratio image for change detection in {SAR} images},
  journal = {IEEE Geoscience and Remote Sensing Letters},
  volume  = {3},
  number  = {3},
  pages   = {349--353},
  year    = {2006}
}

@ARTICLE{qu2022ddnet,
  author    = {Qu, X. and Gao, F. and Dong, J. and Du, Q. and Li, H.-C.},
  title     = {Change detection in synthetic aperture radar images using a dual-domain network},
  journal   = {IEEE Geoscience and Remote Sensing Letters},
  volume    = {19},
  year      = {2022},
  articleno = {4013405},
  pages     = {1--5}
}

@ARTICLE{zhang2023camixer,
  author  = {Zhang, H. and Lin, Z. and Gao, F. and Dong, J. and Du, Q. and Li, H.-C.},
  title   = {Convolution and attention mixer for synthetic aperture radar image change detection},
  journal = {IEEE Geoscience and Remote Sensing Letters},
  volume  = {20},
  pages   = {1--5},
  year    = {2023}
}

@ARTICLE{zhong2025dafnet,
  author    = {Zhong, W. and Song, H. and Deng, X. and Tang, J. and Chen, D. and Gu, Y. and Jin, G.},
  title     = {Directional-aware dual-branch fusion network for {SAR} image change detection},
  journal   = {IEEE Geoscience and Remote Sensing Letters},
  volume    = {22},
  year      = {2025},
  articleno = {4012805},
  pages     = {1--5}
}

@ARTICLE{sun2022structure,
  author    = {Sun, Y. and Lei, L. and Li, X. and Tan, X. and Kuang, G.},
  title     = {Structure consistency-based graph for unsupervised change detection with homogeneous and heterogeneous remote sensing images},
  journal   = {IEEE Transactions on Geoscience and Remote Sensing},
  volume    = {60},
  year      = {2022},
  articleno = {4700221}
}

@ARTICLE{huang2025grsgdaf,
  author    = {Huang, Y. and Yuan, H. and Zhang, Y.},
  title     = {{GRSG-DAF}: A global robust structured graph approach with difference-aware filtering for {SAR} image change detection},
  journal   = {IEEE Transactions on Geoscience and Remote Sensing},
  volume    = {63},
  year      = {2025},
  articleno = {5215016},
  pages     = {1--16}
}

@ARTICLE{liu2013lrr,
  author  = {Liu, G. and Lin, Z. and Yan, S. and Sun, J. and Yu, Y. and Ma, Y.},
  title   = {Robust recovery of subspace structures by low-rank representation},
  journal = {IEEE Transactions on Pattern Analysis and Machine Intelligence},
  volume  = {35},
  number  = {1},
  pages   = {171--184},
  year    = {2013}
}

@ARTICLE{li2025s3cd,
  author    = {Li, W. and Li, Y. and Zhu, Y. and Wang, H.},
  title     = {Unsupervised {SAR} image change detection via structure feature-based self-representation learning},
  journal   = {IEEE Transactions on Geoscience and Remote Sensing},
  volume    = {63},
  year      = {2025},
  articleno = {5218018},
  pages     = {1--18}
}

@article{zhang2026towards,
  title={Towards Interpretable PolSAR Image Classification: Polarimetric Scattering Mechanism Informed Concept Bottleneck and Kolmogorov-Arnold Network},
  author={Zhang, Jinqi and Han, Fangzhou and Zhuang, Di and Zhang, Lamei and Zou, Bin and Yuan, Li},
  journal={IEEE Transactions on Geoscience and Remote Sensing},
  year={2026},
  publisher={IEEE}
}

@article{1,
  title={Review of synthetic aperture radar with deep learning in agricultural applications},
  author={Hashemi, Mahya GZ and Jalilvand, Ehsan and Alemohammad, Hamed and Tan, Pang-Ning and Das, Narendra N},
  journal={ISPRS Journal of Photogrammetry and Remote Sensing},
  volume={218},
  pages={20--49},
  year={2024},
  publisher={Elsevier}
}

@article{2,
  title={A review of multi-class change detection for satellite remote sensing imagery},
  author={Zhu, Qiqi and Guo, Xi and Li, Ziqi and Li, Deren},
  journal={Geo-spatial Information Science},
  volume={27},
  number={1},
  pages={1--15},
  year={2024},
  publisher={Taylor \& Francis}
}

@article{3,
  title={Multi-resolution SAR and optical remote sensing image registration methods: A review, datasets, and future perspectives},
  author={Zhang, Wenfei and Zhao, Ruipeng and Yao, Yongxiang and Wan, Yi and Wu, Peihao and Li, Jiayuan and Li, Yansheng and Zhang, Yongjun},
  journal={arXiv preprint arXiv:2502.01002},
  year={2025}
}

@article{cho2026codernet,
  title={CoDeRNet: Selective Cross-Task Routing under Heterogeneous Supervision for Change Detection and Captioning},
  author={Cho, Eunki and Kim, Hyeon Bae and Kim, Seong Tae},
  journal={arXiv preprint arXiv:2610.34876},
  year={2026}
}

@article{chen2026dachanger,
  title={DAChanger: A remote sensing change detector inspired by differential amplifier circuit for signal energy Decoupling and geometric consistency},
  author={Chen, Peng and Ma, Guorui and Zhang, Haiming and Wang, Di and Fan, Lunjun and Wen, Ya},
  journal={ISPRS Journal of Photogrammetry and Remote Sensing},
  volume={240},
  pages={252--272},
  year={2026},
  publisher={Elsevier}
}

@article{wang2026hisem,
  title={HiSem: Hierarchical Semantic Disentangling for Remote Sensing Image Change Captioning},
  author={Wang, Man and Liu, Chenyang and Li, Wenjun and Ni, Feng and Jia, Bing and Huang, Baoqi and Xia, Riting and Shi, Zhenwei},
  journal={IEEE Transactions on Geoscience and Remote Sensing},
  volume={64},
  pages={5628117--5628117},
  year={2026},
  publisher={IEEE}
}

@article{RSICC,
  title={Remote sensing image change captioning with dual-branch transformers: A new method and a large scale dataset},
  author={Liu, Chenyang and Zhao, Rui and Chen, Hao and Zou, Zhengxia and Shi, Zhenwei},
  journal={IEEE Transactions on Geoscience and Remote Sensing},
  volume={60},
  pages={1--20},
  year={2022},
  publisher={IEEE}
}

@article{li2026sfarsicc,
  title={Enhanced Remote Sensing Image Change Captioning with Sparse Focal Attention},
  author={Li, Lanyu and Niu, Beile},
  journal={Remote Sensing},
  year={2026}
}

@ARTICLE{dgat,
  author={Qin, Pengfei and Liu, Junmin and Li, Lanyu and Tian, Chao and Cao, Xiangyong},
  journal={IEEE Transactions on Geoscience and Remote Sensing}, 
  title={DGAT: Dynamic Gaussian Attenuate Transformer for Remote Sensing Image Change Captioning}, 
  year={2025},
  volume={63},
  number={},
  pages={1-16}}

@ARTICLE{GSCC,
  author={Yang, Heming and Tian, Yu and Yin, Dongshuo and Zhao, Yiming and Sun, Xian and Yu, Hongfeng and Deng, Chubo},
  journal={IEEE Journal of Selected Topics in Applied Earth Observations and Remote Sensing}, 
  title={GSCC: Graph-Structural Relationship Quantification for Remote Sensing Image Change Captioning}, 
  year={2026},
  volume={19},
  number={},
  pages={12284-12300}}

@inproceedings{qiu2021describing,
  title={Describing and localizing multiple changes with transformers},
  author={Qiu, Yue and Yamamoto, Shintaro and Nakashima, Kodai and Suzuki, Ryota and Iwata, Kenji and Kataoka, Hirokatsu and Satoh, Yutaka},
  booktitle={2021 IEEE/CVF International Conference on Computer Vision (ICCV)},
  pages={1951--1960},
  year={2021},
  organization={IEEE}
}

\end{document}